\documentclass[
  reprint,
  amsmath,amssymb,
  aps,
  pre,
  superscriptaddress,
  floatfix,
]{revtex4-2}

\usepackage[font=small,labelfont=bf]{caption}
\usepackage[utf8]{inputenc}
\usepackage{graphicx}
\usepackage{caption}
\usepackage{subcaption}
\usepackage{siunitx}
\usepackage{adjustbox}
\usepackage{xr}
\usepackage{dcolumn}
\usepackage{bm}
\usepackage{booktabs}
\usepackage{enumitem}
\usepackage{hyperref}
\usepackage[mathlines]{lineno}
\usepackage{float} 
\usepackage[labelsep=period]{caption}
\usepackage{appendix}

\usepackage[dvipsnames]{xcolor}
\definecolor{mgreen}{rgb}{0.1,0.7,0.1}

\usepackage{comment}
\newcommand{\revcolor}{blue}

\usepackage{ragged2e}

\begin{document}

\title{One Microstructure, Two Memories: How Repulsive Kicks and Noise Encode Amplitude and Directional Memory in Sheared Suspensions via Self-Organization}

\author{Surendra Padamata}
\email{surendrapsv1997@gmail.com}
\affiliation{Department of Physics, The Pennsylvania State University, University Park, PA 16802, USA}
\author{Alexander Petula}
\affiliation{Department of Mathematics, The Pennsylvania State University, University Park, PA 16802, USA}
\author{Stewart Mallory}
\affiliation{Department of Chemistry, The Pennsylvania State University, University Park, PA 16802, USA}
\affiliation{Department of Chemical Engineering, The Pennsylvania State University, University Park, Pennsylvania, 16802, USA}
\author{Nathan C.\ Keim}
\affiliation{Department of Physics, The Pennsylvania State University, University Park, PA 16802, USA}

\date{\today}

\begin{abstract}

Recent experiments have shown that memories of shear direction and amplitude can coexist and interact in non-Brownian suspensions. However, it remains unclear which aspects of suspension physics generate these memories and how they influence each other. Here we present a 2D minimal kinematic model in which particles interact only through short-range repulsive contact kicks, supplemented by isotropic Gaussian noise. By varying the kick magnitude and noise strength independently, we find that contacts alone write directional memory but do not robustly recover it at large training amplitudes, whereas noise with a standard deviation comparable to the kick size reproduces all of the experimental observations. Using the pair distribution function, we show how both memories are encoded in, and compete for, the same contact microstructure. Finally, we compute a measure that enables a qualitative comparison with experiments, and we give a quantitative prediction for how the characteristic strain $\gamma^*$ depends on particle concentration.

\end{abstract}

\maketitle

\section{Introduction}
\label{sec:sim-introduction}

Oscillatory shear of a non-Brownian suspension---or any material---leads to a basic question: when one applies a deformation and then returns to the original strain, will the sample be changed, and how?
In experiments, repeated cycles reveal sharply different answers depending on strain amplitude $\gamma_T$~\cite{Pine2005-yg,Corte2008-op}: at small $\gamma_T$ the system self-organizes into an absorbing state in which particles retrace a reversible orbit in each cycle, while above a critical amplitude $\gamma_c$ the particles' motions remain diffusive and chaotic \cite{Corte2008-op, Pine2005-yg}. Self-organization can also be interpreted as a memory of the strain amplitude: cycles of amplitude $\gamma_T$ make the particle motions reversible only for deformations of the same strain or smaller, forming an imprint of $\gamma_T$ that becomes obvious when this amplitude is exceeded. This behavior has become a paradigmatic example of self-organized memory that forms with repeated training~\cite{PhysRevLett.107.010603, PhysRevE.88.032306, RevModPhys.91.035002, PhysRevResearch.5.021001}.
Separate studies have revealed that steady shear makes a suspension's structure asymmetric, encoding a memory of direction. When steady shear is stopped and reversed, the effective viscosity due to interparticle interactions drops dramatically, then recovers its value as a new directional memory is formed~\cite{GadalaMaria1980ShearInduced, 2023AcRhe..62..253L}.

\begin{figure}[]
    \centering
    \subfloat{
    \includegraphics[width=0.22\textwidth]{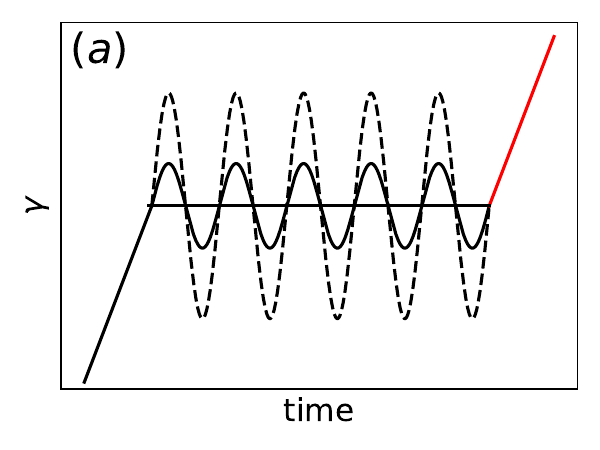}
    }
    \subfloat{
    \includegraphics[width=0.22\textwidth]{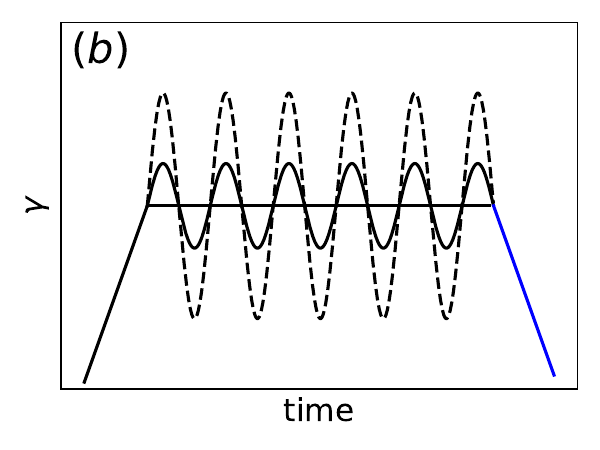}
    }
    \hfill
    \subfloat{
    \includegraphics[width=0.45\textwidth]{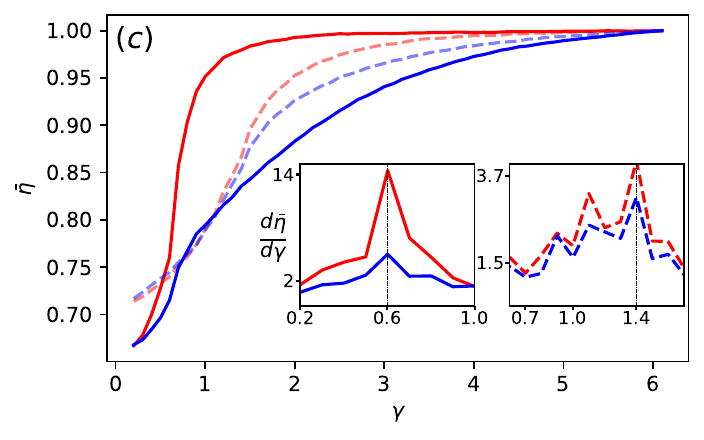}
    }
    \caption{\protect\small\justifying Memories of direction and amplitude coexist.
    \textbf{(a)} Protocol in which the readout (red) matches the direction of the initial steady shear. The oscillatory portion shows training amplitudes $\gamma_T=0.6$ (solid) and $\gamma_T=1.4$ (dashed); only five cycles are drawn for clarity.
    \textbf{(b)} Protocol with the readout (blue) opposite to the initial shear. A half-cycle is added so that no reversal occurs at $\gamma = 0$.
    \textbf{(c)} Normalized viscosity during readout for protocols (a) (red) and (b) (blue); solid and dashed lines correspond to the two values of $\gamma_T$. \emph{Insets}: the derivative of the viscosity peaks at $\gamma_T$. Figure reproduced from Ref.~\cite{ckl2-lcpl}
    }
    \label{fig:modap_vis_dvis}
\end{figure}

In recent experiments that combined oscillatory and steady shear~\cite{ckl2-lcpl}, we showed that these two memories coexist and can attenuate or overwrite each other. Directional memory is retained strongly at small training amplitudes $\gamma_T$, is erased near a characteristic amplitude $\gamma^*$, and re-emerges at larger $\gamma_T$. Notably, $\gamma^*$ likely coincides with the critical amplitude $\gamma_c$. Figure~\ref{fig:modap_vis_dvis}, reproduced from Ref.~\cite{ckl2-lcpl}, illustrates this interplay. Directional memory persists through oscillatory training: the viscosity is lower when the readout opposes the direction of the initial steady shear (blue curves). The insets show that amplitude memory is present for both readout directions but is strongest along the direction of preparation. Each readout therefore carries information about both memories. These experiments motivate the central questions of this work: how a single disordered arrangement of particles encodes both memories, why directional memory returns at large amplitude, and what minimal set of ingredients a model requires to capture the physics of memory.

Here, we shear a 2D system of disks, without hydrodynamics, and identify overlapping particles in each strain step. Overlapping pairs receive small, fixed-size repulsive kicks, added to Gaussian noise of standard deviation $\sigma$. Measurements of the rate of shear-induced particle interactions are compared qualitatively with the experimental viscosity data. Even with $\sigma = 0$, this model shows some isolated memory behaviors from experiments, but it cannot capture the interplay described above. However, with $\sigma$ comparable to the repulsive kick size, we reproduce the memories' coexistence and competition in qualitative detail. 
The successful model is similar to the biased random organization (BRO) scheme introduced by Wilken \emph{et al.}~\cite{PhysRevLett.125.148001}, where they used it to study self-organization toward random close packing under cyclic shear. However that model, and the earlier random organization (RO) model~\cite{Corte2008-op}, evaluated collisions for each entire cycle at once---a scheme that precludes memories of direction formed by steady shear or within a cycle. Resolving small strain steps lets us reproduce and study the system's full observed memory behavior, including the way that large-amplitude oscillatory shear forms a memory of direction.

By keeping the model minimal and kinematic, we show that a purely local interaction with noise can reproduce the coexistence and competition of memories in a more complicated system. Our approach complements earlier work: Ref.~\cite{Petersetal} used full Stokesian dynamics to resolve contact and hydrodynamic contributions to directional memory under shear reversal, and Ref.~\cite{Jocteur2025-ng} treated long-range hydrodynamics as noise to study universality and critical exponents in non-Brownian suspensions. Instead of resolving full dynamics or criticality, or focusing on criticality, here we use a minimal model to identify the smallest ingredients that produce multiple memories and their competition. 

The paper is organized as follows: Section~\ref{sec:sim-model} describes the 2D model, including the collision rule and the noise. Section~\ref{sec:sim-protocols} defines the protocols for writing and reading memory. Section~\ref{sec:sim-results} presents the memory measures as functions of training amplitude and noise strength. It uses the pair correlation function $g(\Delta x, \Delta y)$ and a measure of directional memory $\delta$ to show how the interplay of memories arises. Finally, in Sec.~\ref{sec:phi_scaling} we show how characteristic strains scale with volume fraction, and that the effective exponent steepens with $\phi$ as many-body encounters become important. Section~\ref{sec:sim-discussion} discusses implications, and a future outlook.
\\
\\
\section{Model}
\label{sec:sim-model}

We consider $N_p$ identical disks of radius $a$ in a square periodic cell of side $L$, at area fraction $\phi = N_p\pi a^2/L^2$.
Unless stated otherwise, $N_p = 1040$ and $\phi = 0.35$, so that $L \approx 96.6a$.
The flow is along $x$ and the velocity gradient along $y$.
The cell has fixed periodic images, so the affine displacement is discontinuous across its top and bottom edges; Appendix~\ref{app:sim-details} shows that this faster method matches results obtained with Lees--Edwards boundary conditions~\cite{LeesEdwards1972}, which remove the slip plane.
Motion is overdamped and the shear is quasistatic, so the accumulated strain $\gamma$ sets the timescale of the dynamics.
Each realization starts from uniformly random positions, with overlaps allowed, and results are averaged over $n_\mathrm{trials}$ independent realizations.

\begin{figure}[t]
    \centering
    \includegraphics[width=\columnwidth]{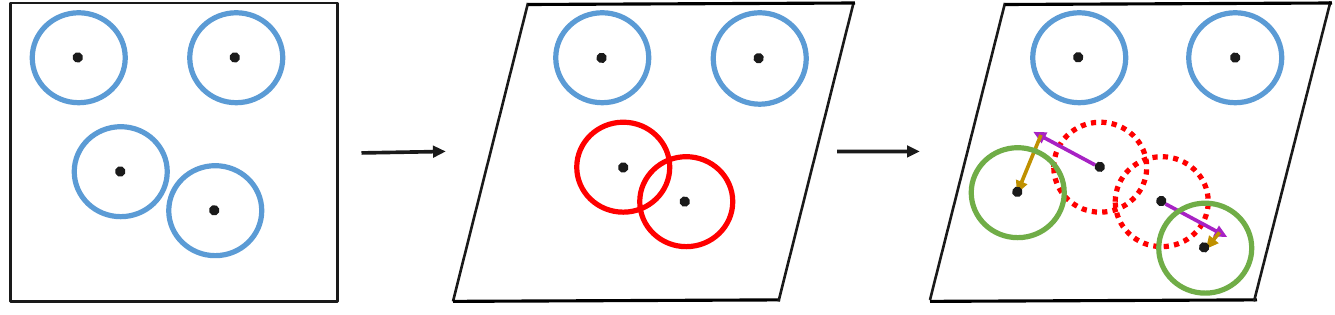}
\caption{\protect\small\justifying One strain increment of the model. Left: configuration before the increment. Middle: after the affine shear step [Eq.~(\ref{eq:affine})], pairs closer than $2a$ overlap (red). Right: each overlapping pair is pushed apart by $\kappa$ along its line of centers (purple arrows), and each of its particles receives a random displacement of standard deviation $\sigma$ (gold arrows) [Eq.~(\ref{eq:kick})]; dotted circles show the positions before the update, green circles after. Adapted from Cort\'e et al.~\cite{Corte2008-op}.
}
    \label{fig:sim_kick_schematic}
\end{figure}

Shear is applied in small increments $\Delta\gamma_k = \pm\Delta\gamma$, each in two stages (Fig.~\ref{fig:sim_kick_schematic}).
First, every particle is displaced affinely,
\begin{equation}
  x_i \to x_i + \Delta\gamma_k\, y_i, \qquad y_i \to y_i .
  \label{eq:affine}
\end{equation}
Second, every pair closer than contact, $r_{ij} < 2a$, is pushed apart, and each of its two particles receives a random displacement. At strain increment $n$,
\begin{equation}
  \bm{r}_i \to \bm{r}_i + \sum_{j\,:\,r_{ij}<2a} \left( \kappa\, \hat{\bm{r}}_{ij} + \bm{\xi}_{ij}^{(n)} \right),
  \label{eq:kick}
\end{equation}
where $\bm{r}_{ij} = \bm{r}_i - \bm{r}_j$ is the minimum-image separation, $r_{ij} = |\bm{r}_{ij}|$, $\hat{\bm{r}}_{ij} = \bm{r}_{ij}/r_{ij}$, and $\kappa > 0$ is the kick size.
Here $\xi_{ij,\alpha}^{(n)}$ is the random displacement applied to Cartesian component $\alpha$ of particle $i$, due to its contact with particle $j$, at increment $n$. These displacements are Gaussian, with $\langle \xi_{ij,\alpha}^{(n)} \rangle = 0$ and
\begin{equation}
  \langle \xi_{ij,\alpha}^{(n)}\, \xi_{kl,\beta}^{(m)} \rangle = \sigma^2\, \delta_{nm}\, \delta_{ik}\, \delta_{jl}\, \delta_{\alpha\beta},
\end{equation}
so they are independent across increments, particles, contacts, and components.

All displacements are applied simultaneously, so a particle with $m$ overlaps receives $m$ kicks and $m$ random displacements. The kick represents the short-range repulsion that separates colliding particles. The random displacement represents the variability of each collision, arising for example from surface roughness or unresolved short-range hydrodynamic interactions. These contributions depend sensitively on the local configuration, so in a model that does not track them they are effectively uncorrelated from one collision to the next. A model that resolves hydrodynamics, for example through the Rotne-Prager-Yamakawa tensor, computes them explicitly and needs no added noise. Because Stokes flow is time reversible, irreversibility originates in collisions, and we apply the noise only there. The model thus captures how a collision perturbs its immediate neighborhood. What it omits is the long-range hydrodynamic disturbance that a collision transmits to distant particles.

Besides $\phi$, the model has three dimensionless parameters: the kick size relative to the particle radius, $\epsilon = \kappa/a$; the noise-to-kick ratio, $\lambda = \sigma/\kappa$; and the strain resolution, $\beta = \kappa/(a\,\Delta\gamma)$, which compares one kick with $a\,\Delta\gamma$, the largest change in the separation of a contacting pair in one increment.
In simulation units $a = 0.1$, and unless noted we use $\kappa = \sigma = 0.01$ and $\Delta\gamma = 0.05$, so that $\epsilon = 0.1$, $\lambda = 1$, and $\beta = 2$. The noise parameter $\lambda$ is varied in Appendix~\ref{app:noise}.

For isolated pair contacts, $\beta > 1/2$ ensures that the repulsive kick is sufficient to resolve overlaps generated by one shear increment, before accounting for noise or other contacts. Kicks two orders of magnitude larger prevent self-organization, and kicks two orders smaller make it prohibitively slow. Appendix~\ref{app:sim-details} tests convergence in $\Delta\gamma$ and $N$.

Unlike random organization~\cite{Corte2008-op} and biased random organization~\cite{PhysRevLett.125.148001}, which test for overlaps once per cycle, the model tests at every strain increment, so it resolves the order of collisions within a cycle and can form a memory of shear direction.

\section{Protocols and observables}
\label{sec:sim-protocols}

\begin{figure}[H]
    \centering
    \includegraphics[width=\columnwidth]{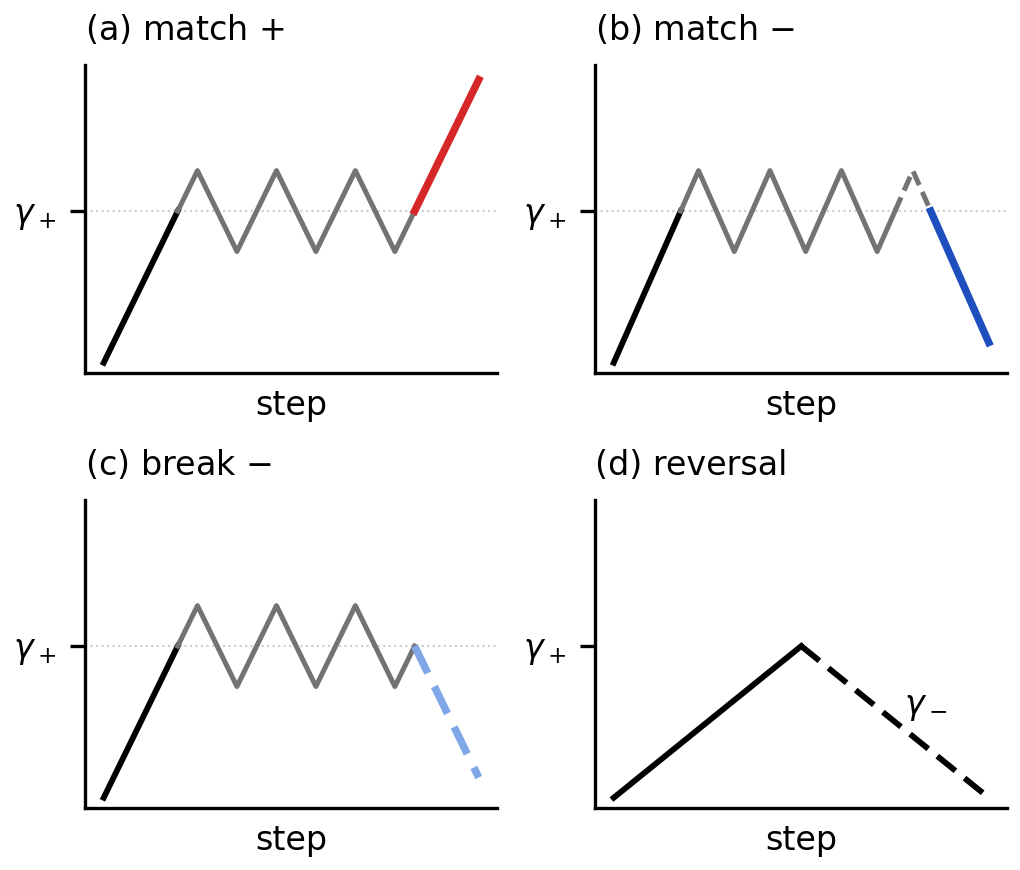}
    \caption{\protect\small\justifying Simulation protocols (schematic; strain $\gamma$ versus strain step).
    In (a--c), a steady preshear (black) to $\gamma_+$ is followed by oscillatory training (gray) of amplitude $\gamma_T$ and a readout.
    \textbf{(a)} Readout in the preshear direction (red), used by match ($+$).
    \textbf{(b)} Match readout in the $-$ direction (blue): one extra half cycle (dashed gray) makes the last training swing point in the readout direction.
    \textbf{(c)} Break readout in the $-$ direction (dashed light blue), from the same trained state as (a).
    \textbf{(d)} Reversal: steady shear to $\gamma_+$, then steady shear in the opposite direction by $\gamma_-$ (dashed black).}
    \label{fig:sim_protocol}
\end{figure}

We follow the two-stage logic of the experiments of Ref.~\cite{ckl2-lcpl} (Fig.~\ref{fig:sim_protocol}).
A steady shear to strain $\gamma_+$, the preshear, first writes a memory of direction.
The system is then trained by oscillatory shear of amplitude $\gamma_T$ about the strain reached at the end of the preshear, for $n_\mathrm{cyc}$ cycles, which writes a memory of amplitude.
Each cycle is a triangle wave, $0 \to \gamma_T \to -\gamma_T \to 0$ relative to that strain, so it begins and ends with shear in the same direction as the preshear.
To isolate each stage, we also apply the preshear alone or the training alone, starting from random positions (Sec.~\ref{sec:sim-pure-protocols}).
In separate tests to see how a memory of direction is overwritten, the preshear is instead followed by a steady shear of strain $\gamma_-$ in the opposite direction [Fig.~\ref{fig:sim_protocol}(d); Sec.~\ref{sec:sim-direction}].

After training, the memory is read out by steady shear in the preshear direction ($s = +$) or against it ($s = -$).
During readout, particles undergo only affine displacements, without kicks or noise, so the trained arrangement is probed without collision-induced rearrangements.
We record the cumulative number of new contacts per particle,
\begin{equation}
  \bar{C}(\gamma) = \frac{1}{N_p} \sum_{\gamma' \le \gamma} n_\mathrm{new}(\gamma'),
  \label{eq:cumulative_contacts}
\end{equation}
where $\gamma \ge 0$ is the magnitude of strain applied since the start of readout, $\gamma'$ runs over the readout steps, and $n_\mathrm{new}(\gamma')$ is the number of pairs that overlap at step $\gamma'$ but did not at the preceding step for readout direction $s$.
New contacts serve as a qualitative proxy for the viscosity measured in experiment, because the viscosity transient after shear reversal in dense non-Brownian suspensions is attributed mainly to contacts breaking and re-forming along the compression axis~\cite{Petersetal}.
Each readout carries both memories: if every training cycle retraces the same trajectories, no new contacts form until $\gamma$ exceeds $\gamma_T$, and the memory of direction appears as a difference between $\bar{C}_+$ (preshear and readout in same direction) and $\bar{C}_-$ (preshear and readout in opposite direction). 

As we use $\bar{C}_\pm$ readout pairs to reveal memories of direction, we also wish to separate the memory of the preshear direction from any memory of direction that was formed by oscillatory training. This is done by taking $\bar{C}_\pm$ readout pairs for each of two variants of the oscillatory training protocol. To generate the \emph{match} pair, one trained system is read out in the $+$ direction [Fig.~\ref{fig:sim_protocol}(a)], and a second, independently trained system receives one extra half cycle, so that its last shear is in the $-$ direction, before it is read out in the $-$ direction [Fig.~\ref{fig:sim_protocol}(b)]. Both readouts continue the shear at the end of training, but differ in their direction relative to the preshear, allowing the match pair to probe the memory of the initial preparation. In the \emph{break} pair, one trained system is read out in both directions [Fig.~\ref{fig:sim_protocol}(a,c)], so the pair measures the asymmetry left at the end of training, whatever its origin.

For each pair we define the asymmetry
\begin{equation}
  \delta = \int_{\gamma_0}^{\gamma_1} \left| \bar{C}_+(\gamma) - \bar{C}_-(\gamma) \right| d\gamma,
  \label{eq:delta}
\end{equation}
where $\gamma_0 = 0.0$ and $\gamma_1 = 5.4$ are the integration limits.
We compute $\delta$ for each realization and then average, which gives $\delta_\mathrm{match}$ and $\delta_\mathrm{break}$.

During training we record the collision activity $N_\mathrm{coll}/N_p$, where $N_\mathrm{coll}$ is the number of overlapping pairs summed over the strain increments of one cycle.
The activity vanishes in an absorbing state, in which every cycle retraces the same trajectories; its late-time average locates the critical amplitude $\gamma_c$ (Sec.~\ref{sec:sim-absorbing-diffusive}).

The structure is characterized by the pair distribution function
\begin{equation}
  g(\bm{r}) = \frac{1}{N_p\rho} \Big\langle \sum_i \sum_{j \neq i} \delta_\mathrm{D}(\bm{r} - \bm{r}_{ij}) \Big\rangle,
  \label{eq:gxy}
\end{equation}
where $\bm{r} = (\Delta x, \Delta y)$ is a pair separation, with $\Delta x$ along the flow and $\Delta y$ along the gradient.
The number density is $\rho = N_p/L^2$, $\delta_\mathrm{D}$ is the two-dimensional Dirac delta, and $\langle \cdot \rangle$ denotes an average over realizations.
For uncorrelated positions, $g = 1$ in the large-system limit. We estimate $g$ by histogramming pair separations (Appendix~\ref{app:gxy}). For our random initial conditions, the contact microstructure is isotropic and uniform (Appendix~\ref{app:baseline}). In plots of $g(\Delta x, \Delta y)$, the green ($\diagdown$) and red ($\diagup$) diagonals mark the compression and extension axes, respectively: the principal axes of the imposed strain rate, along which shear drives pairs together and apart. The yellow dashed circle marks one particle diameter. These references are the same in every plot of $g(\Delta x, \Delta y)$.

Unless noted, $\gamma_+ = 10$ ($\gamma_+ = 5$ for the reversal), $n_\mathrm{cyc} = 10^4$, the readout extends to $\gamma = 10$ in steps of $0.1$, and the activity is averaged over the last 1000 cycles.

\section{Results}
\label{sec:sim-results}

\subsection{Pure protocols: steady shear alone versus oscillatory shear alone}
\label{sec:sim-pure-protocols}

\begin{figure}[]
    \centering
    \begin{subfigure}[b]{0.235\textwidth}
        \centering
        \includegraphics[width=\linewidth]{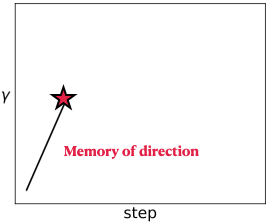}
        \caption{}
    \end{subfigure}
    \begin{subfigure}[b]{0.235\textwidth}
        \centering
        \includegraphics[width=\linewidth]{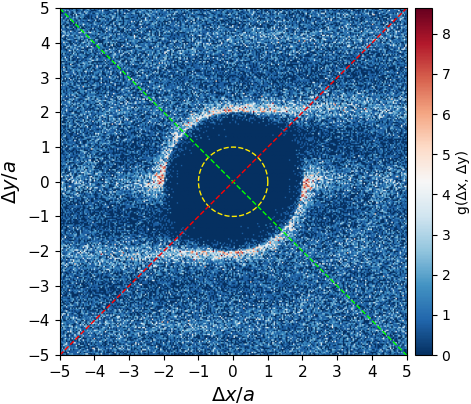}
        \caption{}
    \end{subfigure}
    \hfill
    \begin{subfigure}[b]{0.235\textwidth}
        \centering
        \includegraphics[width=\linewidth]{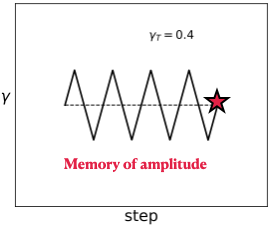}
        \caption{}
    \end{subfigure}
    \begin{subfigure}[b]{0.235\textwidth}
        \centering
        \includegraphics[width=\linewidth]{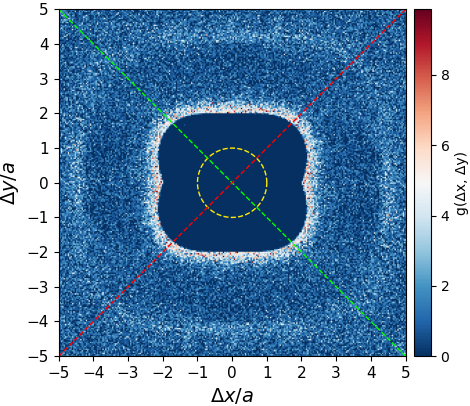}
        \caption{}
    \end{subfigure}
    \hfill
    \begin{subfigure}[b]{0.235\textwidth}
        \centering
        \includegraphics[width=\linewidth]{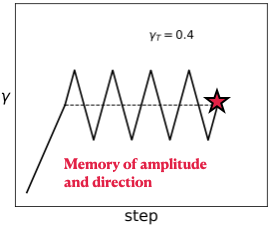}
        \caption{}
    \end{subfigure}
    \begin{subfigure}[b]{0.235\textwidth}
        \centering
        \includegraphics[width=\linewidth]{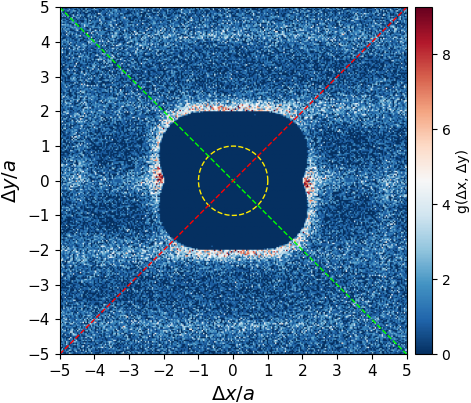}
        \caption{}
    \end{subfigure}
    \caption{\protect\small\justifying Steady shear alone, oscillatory shear alone, and the two combined, each starting from the isotropic configuration of Fig.~\ref{fig:sim_baseline}. \textbf{(a)} Steady-shear protocol: a strain of 10, with no reversal and no oscillation. \textbf{(b)} $g(\Delta x, \Delta y)$ after this steady shear: a ring-like anisotropic structure forms, signaling the memory of direction. Green ($\diagdown$) and red ($\diagup$) diagonals mark the compression and extension axes; the yellow dashed circle marks one particle diameter.
    \textbf{(c)} Oscillatory training protocol at amplitude $\gamma_T = 0.40$, with no prior steady shear. \textbf{(d)} $g(\Delta x, \Delta y)$ after oscillatory shear alone: two horns and a mild butterfly shape, symmetric about the origin. \textbf{(e)} Combined protocol: an initial steady shear followed by oscillatory training at the same amplitude, $\gamma_T = 0.40$. \textbf{(f)} $g(\Delta x, \Delta y)$ after the combined protocol: a structure similar to (d) in overall shape, but with a depletion of particles along the extensional axis that is absent from the purely oscillatory case. This depletion is the residual signature of the memory of direction written by the steady shear. It persists alongside the amplitude memory built by the oscillatory training rather than being overwritten by it. The yellow dashed circle marks radius $a$ around the reference particle at the origin. Parameters: $\phi = 0.35$, $N_p = 1040$, $\kappa = 0.01$, $\sigma = 0.01$, $n_\mathrm{trials} = 10$.}
    \label{fig:sim_pure_protocols}
\end{figure}

Before combining steady and oscillatory shear, as in the experimental protocols, we ask what each does to the microstructure on its own, starting from the same isotropic configuration (Fig.~\ref{fig:sim_pure_protocols}). A steady shear of $\gamma = 10$ leaves a ring-like asymmetric structure, that is depleted along the extensional axis, signaling a memory of direction [Fig.~\ref{fig:sim_pure_protocols}(b)]. The empty disk at the center, marked by a yellow dashed circle at one particle diameter, is not built into the definition of $g(\Delta x, \Delta y)$. It is swept clear by the dynamics: the contact-kick rule of Eq.~(\ref{eq:kick}) displaces overlapping pairs into non-overlapping configurations.

Oscillatory shear at $\gamma_T = 0.40$ builds a distinct structure, with two horns and a butterfly shape [Fig.~\ref{fig:sim_pure_protocols}(d)], despite a much smaller strain per half-cycle than the total steady strain. This structure represents an absorbing state, with particles in reversible, non-overlapping positions for all strains below $\gamma_T$. It is symmetric when exchanging the compression and extension axes, so it carries no directional information, only a memory of amplitude.

\subsection{Coexistence of memories}
\label{sec:sim-pure-vs-combined}

Consistent with rheology experiments~\cite{ckl2-lcpl}, we find the structural signatures of amplitude and directional memory are not mutually exclusive. Preceding the same oscillatory training with a steady shear [Fig.~\ref{fig:sim_pure_protocols}(e,f)] leaves the overall butterfly shape of panel (d) intact but adds a depletion of particles along the extensional axis. This depletion is the directional-memory signature of Sec.~\ref{sec:sim-direction}, now carried alongside the amplitude memory. At this training amplitude, the two memories coexist within a single contact microstructure rather than one overwriting the other.

\subsection{Combining steady and oscillatory shear: erasure and re-entrance}
\label{sec:sim-combined-sweep}

The comparison in Fig.~\ref{fig:sim_pure_protocols} raises an obvious question: does the directional-memory asymmetry survive at every oscillatory training amplitude?

\begin{figure}[]
    \centering
    \begin{subfigure}[b]{0.235\textwidth}
        \centering
        \includegraphics[width=\linewidth]{Images/pairdist_strain0.00_pf0.35_N1040_ncyc0_pre10.0_noise0.0100_noise0.0100.png}
        \caption{}
    \end{subfigure}
    \begin{subfigure}[b]{0.235\textwidth}
        \centering
        \includegraphics[width=\linewidth]{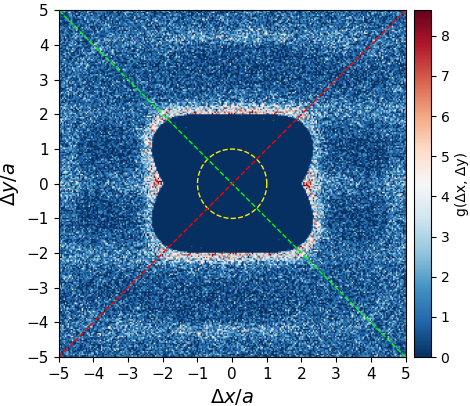}
        \caption{}
    \end{subfigure}
    \hfill
    \begin{subfigure}[b]{0.235\textwidth}
        \centering
        \includegraphics[width=\linewidth]{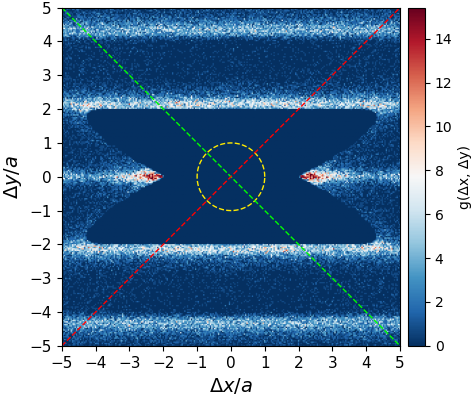}
        \caption{}
    \end{subfigure}
    \begin{subfigure}[b]{0.235\textwidth}
        \centering
        \includegraphics[width=\linewidth]{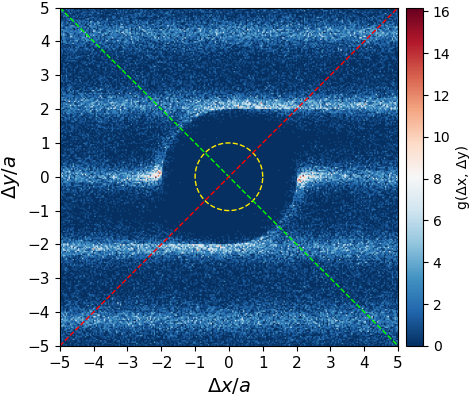}
        \caption{}
    \end{subfigure}
    \caption{\protect\small\justifying Microstructure evolution with training amplitude, steady shear followed by
    oscillatory shear. $g(\Delta x, \Delta y)$ at \textbf{(a)} $\gamma_T = 0$,
    \textbf{(b)} $0.6$, \textbf{(c)} $1.9$, and \textbf{(d)} $3.5$. Panel (a) shows the anisotropic structure left by the initial steady shear alone, with depletion along the extensional axis. This depletion fades with increasing $\gamma_T$ and vanishes by (c), where the system is close to isotropic and amplitude memory is saturated. At the largest amplitude (d), each half cycle is long enough that the oscillatory shear acts approximately as a steady shear, and the anisotropic structure of (a) is recovered. Directional memory reappears while the lobed ring marking amplitude memory disappears: a non-monotonic trade-off that mirrors the re-entrant behavior
    measured experimentally in Ref.~\cite{ckl2-lcpl}. Parameters: $\phi = 0.35$,
    $N_p = 1040$, $\kappa = 0.01$, $\sigma = 0.01$, $n_\mathrm{trials} = 10$.}
    \label{fig:sim_oscillatory_sweep}
\end{figure}

Figure~\ref{fig:sim_oscillatory_sweep} answers this by repeating the combined protocol, an initial steady shear followed by oscillatory training, across a range of amplitudes.
The outcome is not a simple, monotonic erosion of the directional-memory signature. At $\gamma_T = 0.6$, the extensional-axis depletion identified in Fig.~\ref{fig:sim_pure_protocols} is visibly weaker than after steady shear alone [panel (a)], consistent with the amplitude-dependent erasure of directional memory observed experimentally~\cite{ckl2-lcpl}. By $\gamma_T = 1.9$, this depletion signature is not discernible, and the structure is close to isotropic, as though both memories had been erased together.

At the largest amplitude, $\gamma_T = 3.5$, the directional signature reappears and the sharply lobed ring of the smaller amplitudes is lost. Here each half cycle is long enough to emulate steady shear, and the microstructure closely resembles that produced by steady shear alone. This sequence of erasure followed by re-formation is the structural counterpart of the re-entrant recovery of directional memory observed experimentally at large training amplitude~\cite{ckl2-lcpl}.

The effect of noise on the microstructure depends on the training amplitude. Below $\gamma_c$, removing the noise leaves $g(\Delta x, \Delta y)$ nearly unchanged, but at large $\gamma_T$ the contact kicks alone no longer produce the anisotropy. Appendix~\ref{app:noise} examines this regime, varying the noise strength $\sigma$ over three orders of magnitude at $\gamma_T = 3$.

\subsection{Memory of direction: erasure under reverse shear}
\label{sec:sim-direction}

\begin{figure}[]
    \centering
    \includegraphics[width=\linewidth]{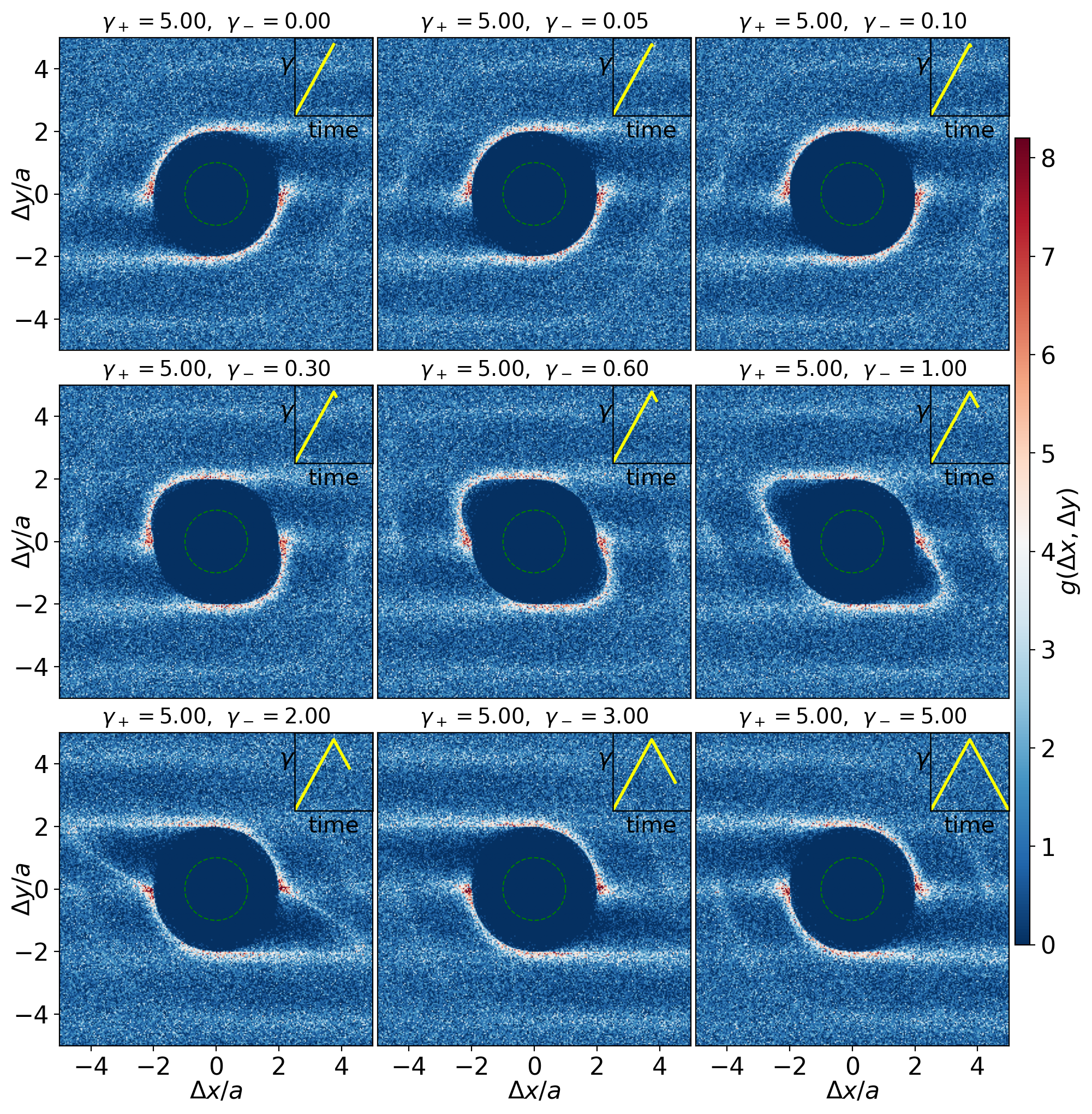}
    \caption{\protect\small\justifying Structural erasure of a directional memory. The system is first sheared forward to $\gamma_+ = 5.00$, then sheared in reverse by an increasing amount $\gamma_-$ (inset strain-time protocol in each panel, yellow) and observe the evolution of the structure. Parameters: $\phi = 0.35$, $N_p = 1040$, $\kappa = 0.01$, $\sigma = 0.01$, $n_\mathrm{trials}=10$.}
    \label{fig:sim_direction_evolution}
\end{figure}

Having established a minimal model, we look towards prior work~\cite{10.1122/1.4766597, PhysRevLett.107.208302, 2023AcRhe..62..253L} that has explored shear-reversal microstructure and its evolution experimentally; here we extend that picture using simulation. Figure~\ref{fig:sim_direction_evolution} tracks $g(\Delta x, \Delta y)$ as a function of the strain in the opposite direction $\gamma_-$ applied after an initial forward shear to $\gamma_+ = 5.00$. At $\gamma_- = 0$, the contact microstructure is strongly anisotropic: concentrated along the compressional axis set by the forward shear, and depleted along the extensional axis. As $\gamma_-$ increases, particles begin gathering along the new compression axis set by the reversed flow, while the structures from the original forward-shear axis dilute. By $\gamma_- = 5.00$, the structure is again essentially indistinguishable from $\gamma_+ = 5.00$, though flipped in orientation.

One further, interesting feature appears at intermediate $\gamma_-$, most notably $\gamma_- = 1.00$ and $2.00$: a propeller-like structure, reminiscent of half the butterfly shape seen under oscillatory shear, forms transiently as the structure transitions between the two orientations. This ``propeller'' is lost as we continue to steady shear. If we instead imagine reversing shear again at $\gamma^- = 2.00$, before this transient structure is lost, we will have begun oscillatory shear with an amplitude $\gamma_T = 1$. The half-butterfly shape at $\gamma^- = 2.00$ is thus the first step in building the symmetric, amplitude-encoding signature of oscillatory shear.
In this sense, Fig.~\ref{fig:sim_direction_evolution} suggests a characteristic strain scale, near $\gamma_- \sim 2$, that separates oscillatory and steady shear. At this strain, the system appears to have erased the asymmetry associated with the prior shear direction, as conjectured in Ref.~\cite{ckl2-lcpl}. We note, however, that the shear protocols in Fig.~\ref{fig:sim_direction_evolution} are equivalent to less than a full cycle of oscillatory shear. In the next section, we see this structure built up over multiple cycles.

\subsection{A closer look at coexistence of memories}
\label{sec:sim-coexistence}

\begin{figure}[]
    \centering
    \includegraphics[width=\linewidth]{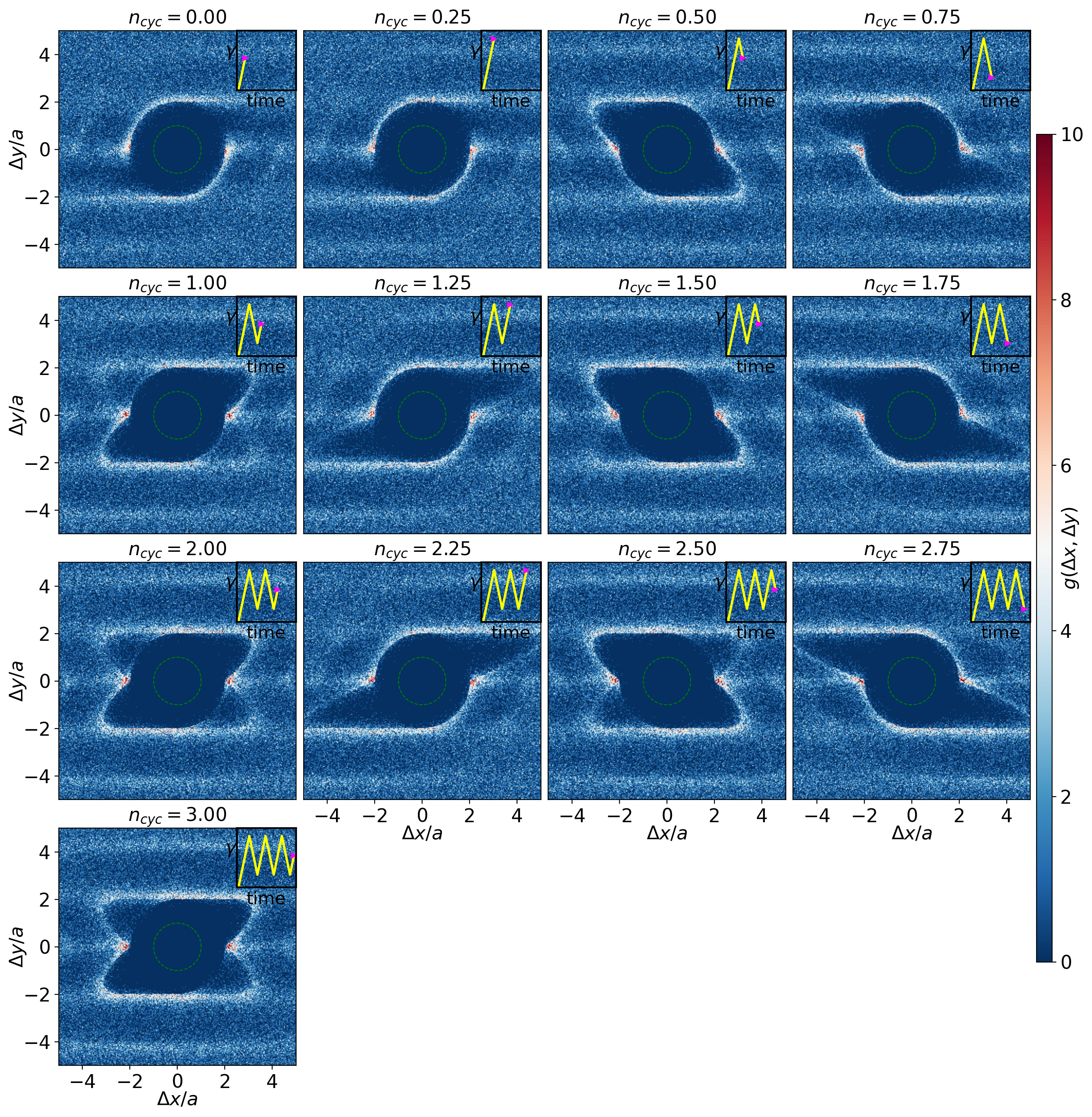}
    \caption{\protect\small\justifying Structural coexistence of direction and amplitude memory. Following forward shear to $\gamma_+ = 10.00$, the system undergoes oscillatory training at $\gamma_T = 1.20$ for an increasing number of cycles $n_{cyc}$ (inset protocol, magenta). The microstructure passes through propeller- and butterfly-like forms within each cycle, with the extension-axis depletion persisting throughout. Parameters: $\phi = 0.35$, $N_p = 1040$, $\kappa = 0.01$, $\sigma = 0.01$, $n_\mathrm{trials}=10$.
    }
    \label{fig:sim_coexist_12}
\end{figure}

In Sec.~\ref{sec:sim-combined-sweep} we examined the steady-state microstructure under combined steady and oscillatory shear. Here we follow it cycle by cycle to see how oscillatory shear reconfigures the steady-shear structure. Figure~\ref{fig:sim_coexist_12} shows the combined protocol of Fig.~\ref{fig:modap_vis_dvis}: an initial forward shear to $\gamma_+ = 10.00$, writing a directional memory as in Sec.~\ref{sec:sim-direction}, followed by oscillatory training at $\gamma_T = 1.20$ for a growing number of cycles $n_{cyc}$. Each column shows the same phase of successive cycles: the reference strain (integer and half-integer $n_{cyc}$) and the positive and negative turning points ($n_{cyc}$ ending in $.25$ and $.75$).

The strongly anisotropic microstructure left by the forward shear is disturbed from the first cycle. Within each cycle, it alternates between a propeller-like form at either turning point and a butterfly-like form at the reference strain. At $n_{cyc} = 0$, the structure is a rounded, tilted depletion zone set by the steady shear. After one cycle ($n_{cyc} = 1$), there are sharply defined lobes along one diagonal, shaped by the positive turning point, and faint lobes corresponding to the negative turning point. The second and third cycle strengthen this negative lobe, so that by by $n_{cyc} = 3$ there is a nearly symmetric butterfly shape that records both turning points.

This is the structural counterpart of the amplitude dependence documented in Refs.~\cite{ckl2-lcpl, PhysRevLett.113.068301}: oscillatory training writes a new amplitude memory by reorganizing the same microstructure that stores the memory of direction, and how much of the initial anisotropic structure survives depends on $\gamma_T$.

\subsection{Absorbing and diffusive states: locating the critical amplitude \texorpdfstring{$\gamma_c$}{gamma\_c}}
\label{sec:sim-absorbing-diffusive}

Figure~\ref{fig:sim_coexist_12} follows the microstructure through only the first few training cycles, which raises an obvious question: does the structure keep evolving as $n_\mathrm{cyc} \to \infty$, or does it settle into a steady state? In the random-organization picture, the answer depends on the training amplitude \cite{Corte2008-op}. Below a critical amplitude $\gamma_c$, the system reaches an absorbing state in which particles stop colliding and the structure stops changing; above it, collisions persist and the structure keeps fluctuating. To determine which regime our training amplitudes fall in, we locate $\gamma_c$ using the diagnostic introduced by Cort\'e et al.~\cite{Corte2008-op}: the number of particle collisions occurring \emph{during} each training cycle, tracked over cycle number $n_\mathrm{cyc}$ for a range of training amplitudes $\gamma_T$.

\begin{figure}[]
    \centering
    \includegraphics[width=\columnwidth]{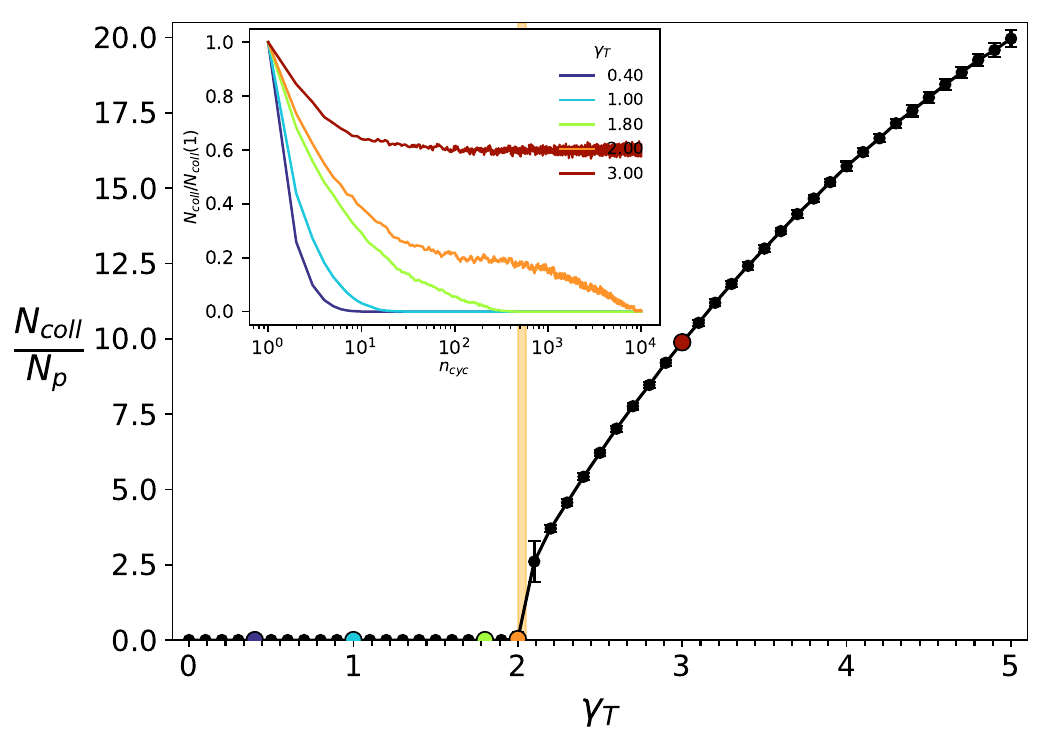}
    \caption{\protect\small\justifying Dynamical phase transition at $\phi = 0.35$ and $\sigma = 0.01$. Main panel: collisions per particle per training cycle, $N_\mathrm{coll}/N_p$, averaged over the last $1000$ of $10{,}000$ cycles, versus training amplitude $\gamma_T$. Activity is zero in the absorbing phase up to $\gamma_T = 2.0$ and nonzero above it, rising steadily with $\gamma_T$ in the diffusive phase. The shaded band marks the estimated critical amplitude, $\gamma_c \approx 2.0 \pm 0.05$. Error bars are the standard deviation across $20$ trials. Inset: collisions per cycle, normalized to the first cycle, versus $n_\mathrm{cyc}$ for the amplitudes highlighted in color in the main panel. For $\gamma_T \le 2.00$, collisions decay to zero, with an approach that slows sharply near $\gamma_c$. At $\gamma_T = 3.00$, they plateau at a nonzero, fluctuating level.
    }
    \label{fig:phase_transition}
\end{figure}

The inset of Fig.~\ref{fig:phase_transition} shows the collision count over $10{,}000$ training cycles. At small $\gamma_T$, collisions fall to zero within a few cycles and stay there: the suspension reaches an absorbing state in which the forward and reverse halves of every subsequent cycle retrace the same particle trajectories. As $\gamma_T$ increases, the approach to this state slows sharply, and at $\gamma_T = 2.00$ collisions reach zero only after several thousand cycles. At $\gamma_T = 3.00$, collisions instead plateau at a persistently nonzero, fluctuating level for the entire run, so the system remains diffusive rather than undergoing a slow transient. Because convergence slows near the transition, locating $\gamma_c$ reliably requires runs of several thousand cycles.

To locate the transition, we average the steady-state activity $N_\mathrm{coll}/N_p$ over the last $1000$ cycles, in 20 trials at each $\gamma_T$ (main panel of Fig.~\ref{fig:phase_transition}). The activity is zero up to $\gamma_T = 2.0$, becomes nonzero at $\gamma_T = 2.1$, and grows steadily at larger amplitudes. The large error bar at $\gamma_T = 2.1$ reflects trial-to-trial variation: so close to $\gamma_c$, some realizations may still be approaching an absorbing state after $10{,}000$ cycles. We therefore place the critical amplitude at $\gamma_c \approx 2.0 \pm 0.05$. This estimate confirms that the model, with noise, retains the absorbing-state phase transition of the random-organization model of Cort\'e et al.~\cite{Corte2008-op}, with activity as the order parameter and $\gamma_T$ as the control parameter.

\subsection{A quantitative comparison: cumulative contacts and the \texorpdfstring{$\delta$}{delta} measure}
\label{sec:sim-delta}

Having located $\gamma_c$, we turn to the other strain scale measured experimentally, $\gamma^*$ \cite{ckl2-lcpl}. In experiments, memory was read out through viscosity. At the experimental concentration, the excess viscosity of a suspension is generated overwhelmingly by particle pairs driven together along the compression axis, that is, by new contacts (Appendix.~\cite{Petersetal}). This suggests a direct structural proxy for viscosity within the model: the cumulative number of new contacts formed during readout as defined in Eq.~\ref{eq:cumulative_contacts}

\begin{figure}[]
    \centering
    \newcommand{\hgap}{-0.3em}   
    \newcommand{\vgap}{-0.3em}   
    \captionsetup[subfigure]{skip=0pt, aboveskip=-12pt, belowskip=0pt}
    \begin{subfigure}[b]{0.235\textwidth}
        \centering
        \includegraphics[width=\linewidth]{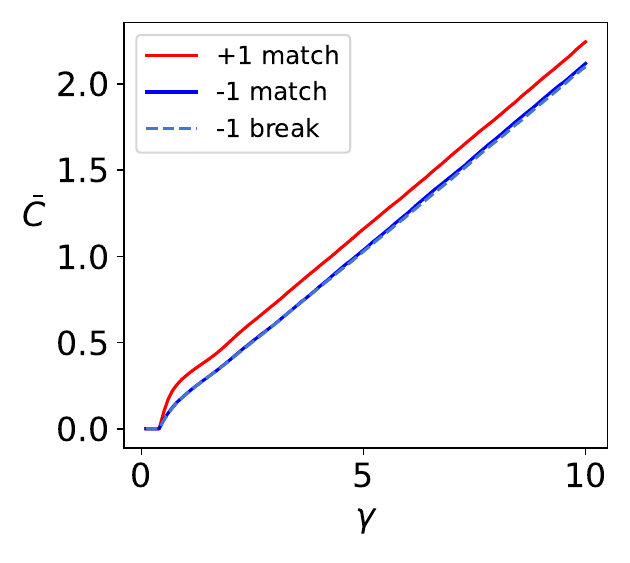}
        \caption{}
    \end{subfigure}%
    \hspace{\hgap}%
    \begin{subfigure}[b]{0.235\textwidth}
        \centering
        \includegraphics[width=\linewidth]{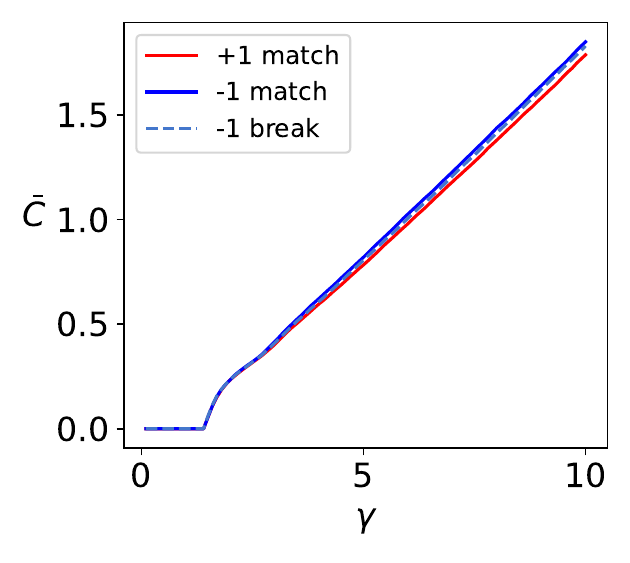}
        \caption{}
    \end{subfigure}
    \\[\vgap]
    \begin{subfigure}[b]{0.235\textwidth}
        \centering
        \includegraphics[width=\linewidth]{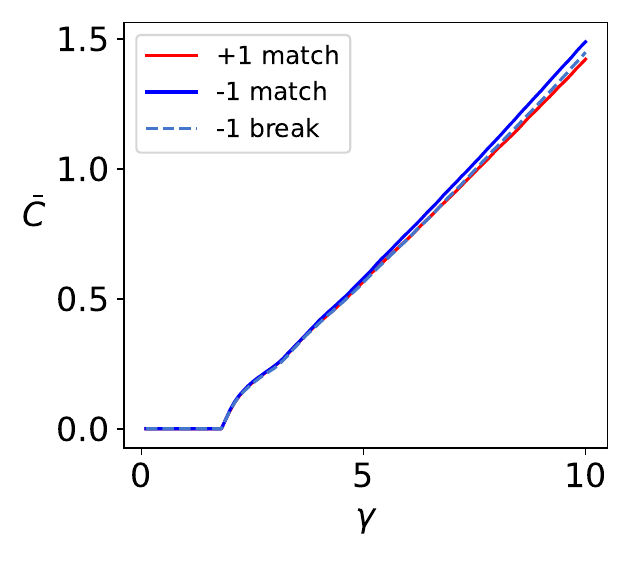}
        \caption{}
    \end{subfigure}%
    \hspace{\hgap}%
    \begin{subfigure}[b]{0.235\textwidth}
        \centering
        \includegraphics[width=\linewidth]{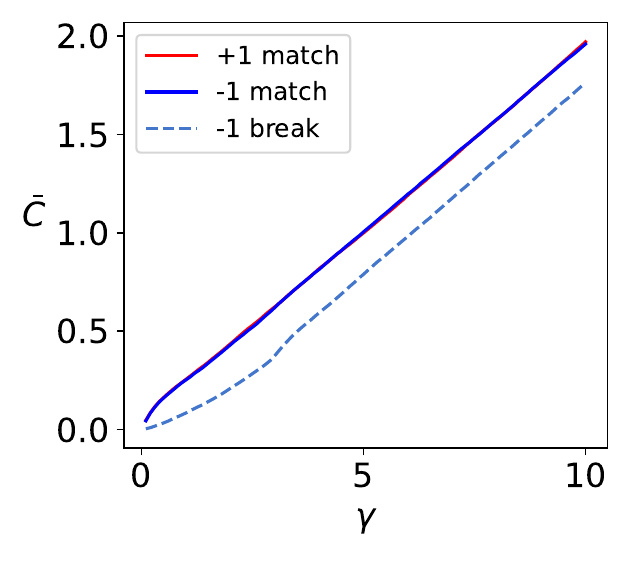}
        \caption{}
    \end{subfigure}
    \caption{\protect\small\justifying Cumulative new contacts $\bar{C}(\gamma)$ during readout at $\sigma = 0.01$, for training amplitudes \textbf{(a)} $\gamma_T = 0.6$, \textbf{(b)} $\gamma_T = 1.4$, \textbf{(c)} $\gamma_T = 2.0$, and \textbf{(d)} $\gamma_T = 3.0$. Readout either continues in the training direction ($+1$, red) or is reversed ($-1$; match protocol solid blue, break protocol dashed light blue). At small $\gamma_T$ (a), the $+1$ curve lies well above both $-1$ curves, which nearly coincide. As $\gamma_T$ approaches $\gamma_c$ (b, c), the three curves converge and directional memory is erased. Above $\gamma_c$ (d), the break curve separates from the still overlapping $+1$ and match curves: directional memory re-emerges, specific to the break protocol.}
    \label{fig:sim_delta_curves}
\end{figure}

Figure~\ref{fig:sim_delta_curves} shows this progression at four representative training amplitudes. At $\gamma_T = 0.6$, continuing in the training direction produces substantially more new contacts than reversing, whether the reversal follows the match or the break protocol. As $\gamma_T$ increases toward $\gamma_c$, the three curves become nearly indistinguishable. Above $\gamma_c$, the break curve separates again while the match and $+1$ curves remain together. This mirrors the pattern seen structurally in $g(\Delta x, \Delta y)$ (Fig.~\ref{fig:sim_oscillatory_sweep}): erasure of the asymmetry at intermediate amplitude, followed by a new asymmetry, specific to the break protocol, at larger amplitude.

Repeating the protocols of Fig.~\ref{fig:modap_vis_dvis} in simulation, with readout either along or against the initial steady shear, shows that each readout carries both memories (Appendix~\ref{app:readout}). No new contacts form until the readout strain exceeds $\gamma_T$, marking the amplitude, and the two readout directions differ at small $\gamma_T$ but coincide at large $\gamma_T$, revealing a memory of direction that training erases. To follow this competition across training amplitudes, we condense each pair of readouts into the asymmetry measure $\delta$.

\begin{figure*}[]
    \centering
    \begin{subfigure}[b]{0.32\textwidth}
        \centering
        \includegraphics[width=\linewidth]{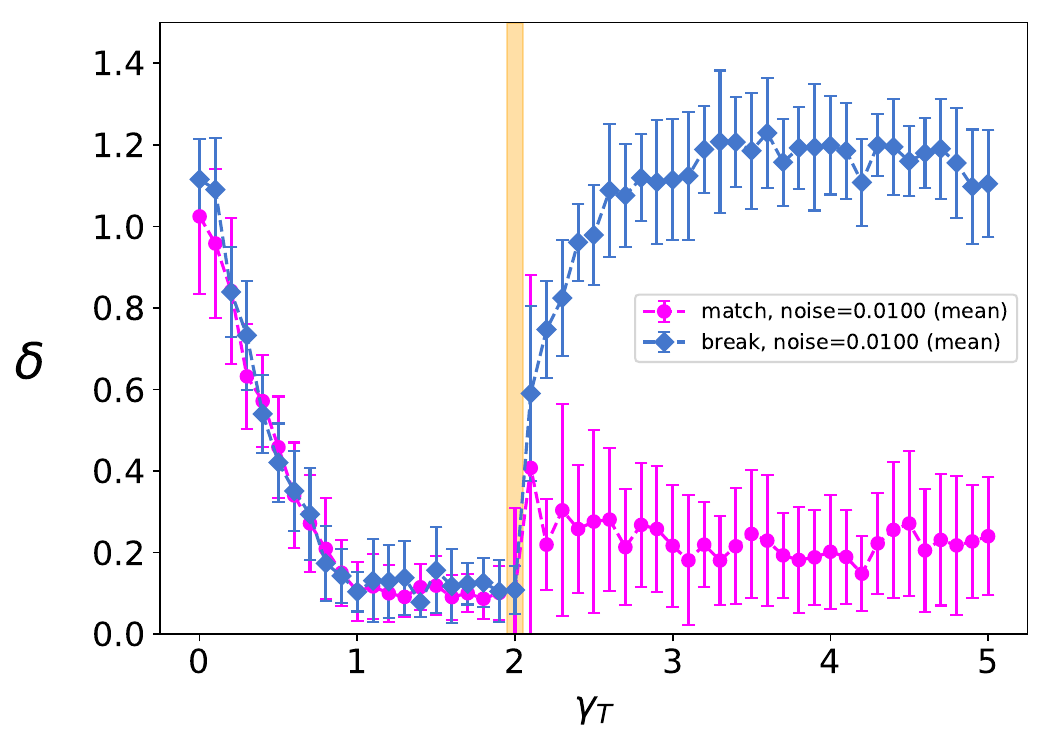}
        \caption{}
    \end{subfigure}\hfill
    \begin{subfigure}[b]{0.32\textwidth}
        \centering
        \includegraphics[width=\linewidth]{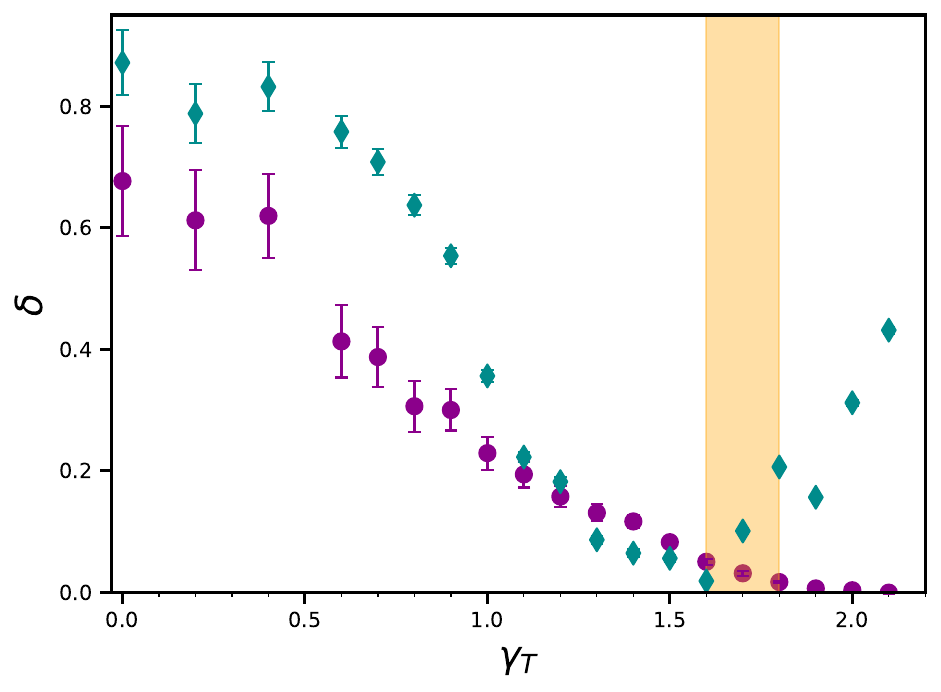}
        \caption{}
    \end{subfigure}\hfill
    \begin{subfigure}[b]{0.32\textwidth}
        \centering
        \includegraphics[width=\linewidth]{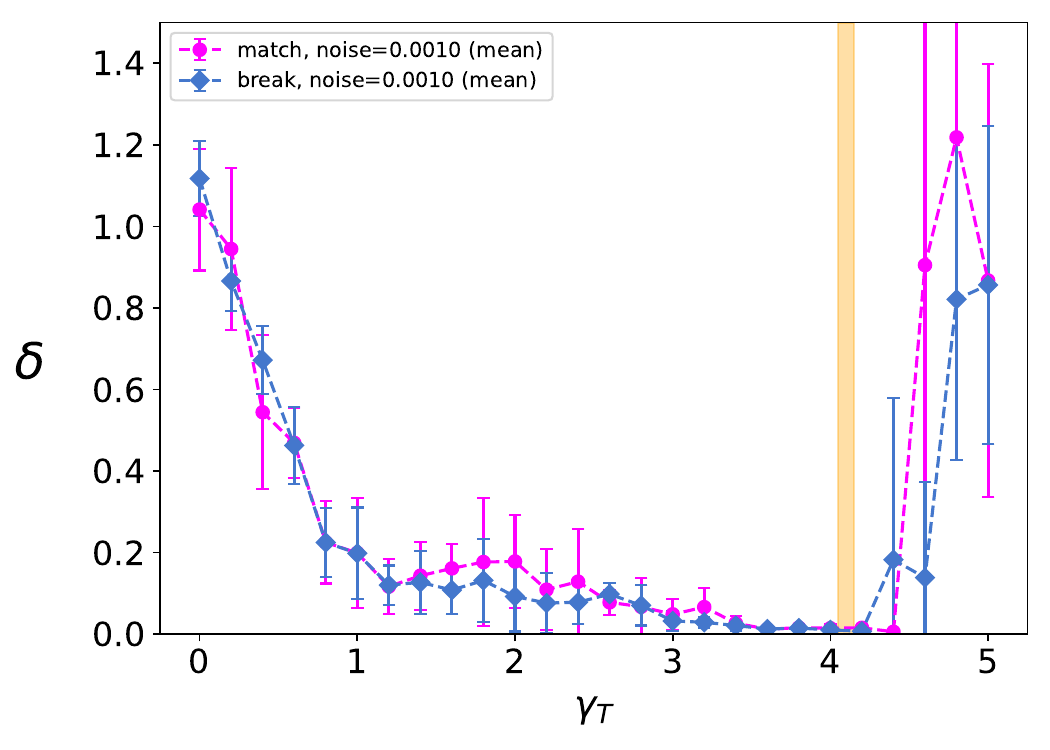}
        \caption{}
    \end{subfigure}
    \caption{\protect\small\justifying Asymmetry measure $\delta$ versus training amplitude $\gamma_T$ for match (magenta circles) and break (blue circles) protocols.
    \textbf{(a)} Simulation with noise ($\sigma = 0.01$, $10{,}000$ training cycles), with $\delta/N_p$ computed from cumulative contacts as in Fig.~\ref{fig:sim_delta_curves}. Both measures decay together to a minimum near $\gamma_T \approx 2.0$. Above $\gamma_c \approx 2.0$, $\delta_\mathrm{break}$ recovers to roughly its untrained value while $\delta_\mathrm{match}$ stays near the floor. Error bars are the standard deviation across $20$ trials.
    \textbf{(b)} Experiment at $\phi = 0.30$ \cite{ckl2-lcpl}, showing the same erasure of $\delta_\mathrm{match}$ at $\gamma^*_m$ and recovery of $\delta_\mathrm{break}$ above $\gamma^*_b$.
    \textbf{(c)} Simulation without noise ($\sigma = 0$, $5000$ training cycles, $6$ trials). Erasure occurs only at larger amplitude, near $\gamma_T \approx 3.8$, and $\delta_\mathrm{match}$ does not stay near the floor above $\gamma_c$, in contrast to (a) and (b).}
    \label{fig:sim_delta_summary}
\end{figure*}

Figure~\ref{fig:sim_delta_summary} shows that $\delta$ reproduces the experimental trend~\cite{ckl2-lcpl}. The magenta circles show $\delta_\mathrm{match}$ over a range of training amplitudes $\gamma_T$. Since the match readouts differ only in their direction relative to the preshear (Sec.~\ref{sec:sim-protocols}), $\delta_\mathrm{match}$ isolates the memory of the initial preparation. Starting from $\delta \approx 1$ at $\gamma_T = 0$, it falls with increasing $\gamma_T$ and reaches its minimum at $\gamma_T \approx 2.0$, which we define as $\gamma^*_m$. Beyond this point the memory of the preparation is lost: $\delta_\mathrm{match}$ stays small, at roughly $0.2$ to $0.3$ with large trial-to-trial scatter, out to $\gamma_T = 5$.

The blue circles show $\delta_\mathrm{break}$. Since both break readouts start from the same trained state (Sec.~\ref{sec:sim-protocols}), $\delta_\mathrm{break}$ measures the asymmetry left at the end of training, whatever its origin. $\delta_\mathrm{break}$ decays with $\delta_\mathrm{match}$ to a minimum near the noise floor at $\gamma_T \approx 2.0$, which we define as $\gamma^*_b$. Between $\gamma_T = 2.0$ and $2.2$ the two separate abruptly, and for $\gamma_T \gtrsim 3.0$,  $\delta_\mathrm{break}$ has recovered to its untrained level. This erasure-and-recovery strain $\gamma^*$ coincides with the critical amplitude $\gamma_c \approx 2.0 \pm 0.05$, identified independently from collision activity (Sec.~\ref{sec:sim-absorbing-diffusive}).
This reproduces the experiment [Fig.~\ref{fig:sim_delta_summary}(b)], where $\delta_\mathrm{match}$ is erased at $\gamma^*_m$, $\delta_\mathrm{break}$ recovers above $\gamma^*_b$, and $\gamma^*$ coincides matches a previously-reported $\gamma_c$ \cite{ckl2-lcpl}. However, in simulations without noise [Fig.~\ref{fig:sim_delta_summary}(c)], erasure shifts to $\gamma_T \approx 3.8$ and $\delta_\mathrm{match}$ rises again above $\gamma_c$. Thus noise comparable to the kick size is needed for agreement with experiment.

This behavior has a simple interpretation. Above $\gamma_c$, the system no longer settles into an absorbing state, and so it will be changed by every half-cycle of shear. Therefore at the turning points $\pm \gamma_T$ the system may encode the most recent direction of shear. This must be true in the limiting case $\gamma_T \to \infty$, which is equivalent to steady shear in alternating directions. The break protocol, in which training and readout directions differ, reveals this new memory as a strong asymmetry, while the match protocol, in which training ends in the readout direction, does not. Together with the structural evidence from $g(\Delta x, \Delta y)$, this shows that local contact kicks with noise of comparable magnitude suffice to reproduce the coexistence and competition of directional and amplitude memory: loss of directional memory at intermediate amplitude, its re-entrant recovery above $\gamma_c$, and the agreement of $\gamma^*$ with $\gamma_c$.

\subsection{Scaling of the characteristic strains with volume fraction}
\label{sec:phi_scaling}

\begin{figure}[]
    \centering
    \includegraphics[width=\columnwidth]{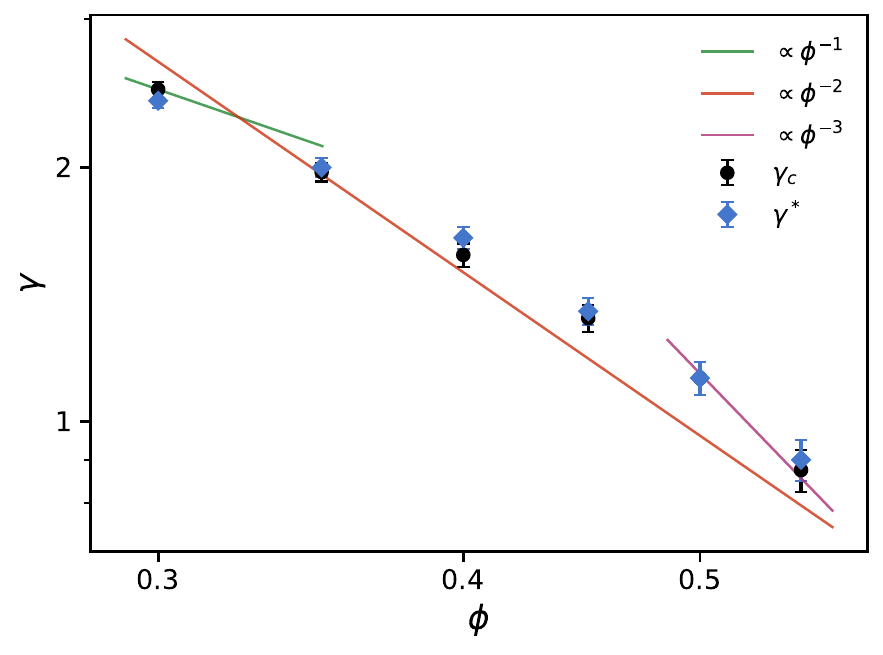}
    \caption{\protect\small\justifying Characteristic strains versus volume fraction on logarithmic axes: the critical amplitude $\gamma_c$ (black circles) and the erasure-and-recovery strain $\gamma^*$ (blue diamonds), at $\sigma = 0.01$. Lines are fits of $A\phi^{n}$ to $\gamma_c$ with fixed exponent $n$ and only the prefactor $A$ free: $n = -1$ (green) for $\phi \le 0.40$, $n = -3$ (purple) for $\phi \ge 0.45$, and $n = -2$ (orange) over the full range. Error bars are half the $\gamma_T$ grid spacing.}
    \label{fig:strain_scales_phi}
\end{figure}

To test how the characteristic strains depend on concentration, we repeated the training and readout protocols for several $\phi$ in the range $0.30 \le \phi \le 0.55$. For each $\phi$, we located $\gamma_c$ and $\gamma^*$ by sampling several $\gamma_T$ spaced $0.05$ apart. Both $\gamma_c$ and $\gamma^*$ decrease with $\phi$ and remain close to each other across the full range (Fig.~\ref{fig:strain_scales_phi}), so the coincidence $\gamma^* \approx \gamma_c$ found at $\phi = 0.35$ holds at every volume fraction studied. On logarithmic axes, no single power law $\phi^{n}$ describes the data. At low $\phi$ the data follow the shallower $\phi^{-1}$ line, and at higher $\phi$ they steepen toward $\phi^{-2}$. Between the two highest volume fractions the slope steepens further, to about $-2.5 \pm 0.8$, but this is not resolved from $-2$ at our grid spacing. The two strains follow the same trend within error throughout.

The steepening could have a simple interpretation in terms of encounters. The rate at which a particle meets others under shear is proportional to $\phi$, so if irreversibility were set by two-body collisions alone, the critical strain would scale as $\phi^{-1}$. An exponent of $-2$ instead indicates that the relevant events involve a second neighbor: a collision whose displacement creates a further collision, which requires one more factor of $\phi$. The same counting argument for the $\phi^{-2}$ scaling of $\gamma_c$ was made in Ref.~\cite{GeElfring2022}, and the absorbing-state transition itself has been argued to lie in the conserved directed percolation class~\cite{Menon2009}. The crossover from $-1$ toward $-2$ could therefore signal the growing importance of three-body encounters as the suspension becomes more crowded, with a hint of still higher-order encounters at the largest $\phi$. Testing this will require experiments, as well as measures that resolve three-body encounters directly, unlike the pairwise $g(\Delta x, \Delta y)$.

\section{Discussion}
\label{sec:sim-discussion}

A minimal kinematic model, with short-range, noisy repulsive kicks, reproduces the central experimental observation of Ref.~\cite{ckl2-lcpl}: directional and amplitude memories coexist and compete, because both are encoded in distinct but overlapping features of short-range structure. A steady shear creates an anisotropic structure, and both reversal or oscillatory training generally reshape this while forming their own distinct signatures. The memory of direction is preserved by the depletion of particles along the extension axis (Sec.~\ref{sec:sim-coexistence}), which can be tracked independently of the amplitude-dependent reshaping of the rest of the microstructure. In the limit of large strains, thus oscillatory shear can be viewed, at least locally, as a sequence of steady-shear intervals, two per cycle. Over many cycles, however, the structures produced by steady and oscillatory shear diverge, so this picture holds only over short times and does not describe the fully trained state.

Our results show that erasure of history can be nuanced and elusive. Upon reversal after steady shear, there is no strain at which the structure becomes symmetric (Fig.~\ref{fig:sim_direction_evolution}). The opposite directions of shear do not cancel each other out. From this test alone, one might conclude that a uniaxially driven suspension can never be symmetric. In general, oscillatory training also fails to make the system symmetric. At $\gamma_T=0.6$, extension-axis depletion persists, so directional memory remains despite the symmetric appearance. In the limit of larger amplitude (Fig.~\ref{fig:sim_oscillatory_sweep}), the directional signature is overwritten with a new one, while the amplitude signature is erased. There \emph{is}, however, a special strain amplitude, $\gamma^* = \gamma_c$, at which the system is most symmetric and loses the ability to store memory of direction in its microstructure.

The interplay of memories is thus tied to a single strain scale. Collision activity alone gives $\gamma_c \approx 2.0 \pm 0.05$, separating absorbing from diffusive states \cite{Corte2008-op}. Independently, $\delta_\mathrm{match}$ and $\delta_\mathrm{break}$ decay together below $\gamma_c$ and separate abruptly just above it, with $\delta_\mathrm{break}$ recovering while $\delta_\mathrm{match}$ stays near the floor (Fig.~\ref{fig:sim_delta_summary}). Thus $\gamma^* \approx \gamma_c$, as in experiments \cite{ckl2-lcpl}. Above $\gamma_c$, the system no longer reaches an absorbing state, and the structure is dominated the most recent direction of shear, which the break protocol exposes and the match protocol does not.

We find that noise is essential to this agreement. Without it, $\delta_\mathrm{break}$ recovers only weakly and depends sensitively on kick magnitude, and $\delta_\mathrm{match}$ does not stay near zero above $\gamma_c$ (Sec.~\ref{sec:sim-delta}). Noise comparable to the kick size yields the large-amplitude behavior seen in experiments, while also lowering $\gamma_c$ and speeding self-organization. It may stand in for unresolved hydrodynamic fluctuations \cite{Jocteur2025-ng} or contact stochasticity, preventing overly ordered configurations that are robust to large strain, as suggested in earlier work on biased random organization \cite{PhysRevLett.125.148001}. Simulations using the Rotne-Prager-Yamakawa (RPY) approximation to hydrodynamics~\cite{rotne1969,yamakawa1970}, instead of noise, gave qualitatively and quantitatively similar results to the present model, at much greater computational cost. A direct comparison would clarify the role of hydrodynamics in memory formation.

We note that our noise differs from the noise that preserves the capacity for multiple transient memories. In those previous simulations and experiments~\cite{PhysRevLett.107.010603,PhysRevE.88.032306,PhysRevLett.113.068301}, ``noise'' acted on all particles in each cycle, destroying the absorbing state but preserving the system's ability to ``learn'' multiple amplitudes or reliably adapt to a reduction in amplitude. (The kicks given to colliding particles could also be partly or fully random~\cite{PhysRevE.88.032306}.) Here, noise acts only on overlapping particles and vanishes once collisions stop. We therefore expect the model to lose memory capacity after many training cycles, as in the low-noise experiments of Ref.~\cite{PhysRevLett.113.068301}. Noise acting only on active constraints (a displacement noise), as in our model, parallels stochastic gradient descent (SGD), where noise arises from randomly sampling which constraints are applied (a selection noise). Recent work by Zhang et al.~\cite{Zhang2026} suggests a connection between SGD and biased random organization. The analogy extends to classification: separating the neural manifolds of different classes until none overlap mirrors random organization driving an initially random configuration into a non-overlapping state. Whether the coexistence and interplay of memories seen here has a counterpart in learning, in artificial or biological neural networks, remains an interesting open question.

The volume-fraction dependence of the characteristic strains (Fig.~\ref{fig:strain_scales_phi}) provides a quantitative link to experiment. In our model, $\gamma_c$ and $\gamma^*$ coincide over $\phi=0.30$–$0.55$, while their effective scaling exponent steepens from about $-1$ to $-2$. Binary encounters set the strain scale at low $\phi$; at higher $\phi$, encounters propagate to a second neighbor and the scaling approaches the $\phi^{-2}$ dependence measured for both $\gamma_c$ and the viscosity recovery strain after shear reversal~\cite{Pine2005-yg, GadalaMaria1980ShearInduced, 2023AcRhe..62..253L}. The minimal model with local kicks and noise thus reproduces the experimental exponent only when many-body crowding dominates, suggesting that $\phi^{-2}$ scaling reflects three-body rather than binary encounters. Whether the exponent steepens further as more neighbors become involved near close packing remains to be tested. 

In summary, the coexistence, competition, and re-entrant recovery of directional and amplitude memory require neither detailed hydrodynamics nor detailed contact mechanics: local repulsive kicks with comparable noise suffice. This places memory coexistence and competition within the framework of random organization, suggesting they are generic to driven disordered systems that self-organize through local, stochastic rearrangements. The minimal model that captures them constrains the pathways to self-organization in ways that may carry over to non-equilibrium systems with different physics and other kinds of memory.

There are several directions for further study. Extending the model to 3D and to multi-dimensional driving, such as two-axis shear, will test whether one contact structure can hold memories of more than one driving direction. The horizontal banding seen in pairwise distribution plots could be an artifact of the uniform particle size, and so introducing polydispersity might remove this feature. We also believe that with polydispersity the structure could be isotropic or maybe hyperuniform, like observed in Ref.~\cite{PhysRevLett.125.148001}. Computing the stress during readout, in place of cumulative new contacts, would allow quantitative comparison with rheology. Finally, $g(\Delta x, \Delta y)$ can be measured directly in real suspensions with laser-sheet fluorescence imaging, providing a structural test of the proposed mechanism without relying on bulk viscosity. Each of these directions uses this conceptually simple system to unravel the complexities of self-organized memory.

\section*{Acknowledgements}
\label{sec:acknowledgements}
This work was supported by the Human Frontier Science Program (Ref.\ No.\ RGP0017/2021). SP is grateful for helpful discussions with Muhittin Mungan and David Radice. 

\bibliography{bibliography}

\clearpage

\appendix
\setcounter{figure}{0}
\renewcommand{\thefigure}{\thesection\arabic{figure}}

\section{Simulation Details}
\label{app:sim-details}

\subsection{Baseline: an isotropic contact structure}
\label{app:baseline}
\begin{figure}[]
    \centering
    \includegraphics[width=0.45\textwidth]{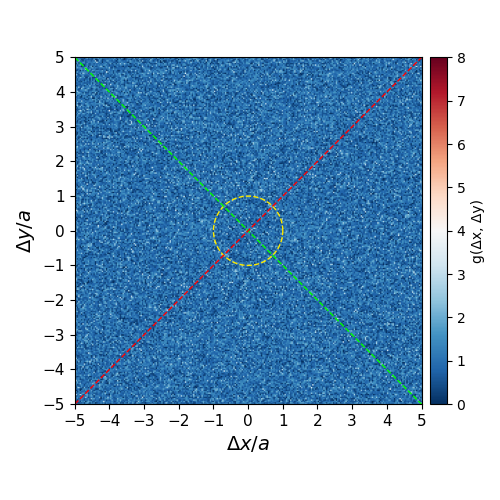}
    \caption{\protect\small\justifying Pairwise distribution function $g(\Delta x, \Delta y)$ for an unsheared, randomly initialized configuration. The microstructure is isotropic, with no preferred angular direction or spatial features. The green ($\diagdown$) and red ($\diagup$) diagonals mark the compression and extension axes respectively: the principal axes of the imposed strain rate, along which shear drives pairs together and apart; the yellow dashed circle is a reference for one particle diameter, the same fixed reference frame used in every subsequent plot of $g(\Delta x, \Delta y)$. Parameters: $\phi = 0.35$, $N_p = 1040$, $\kappa = 0.01$, $\sigma = 0.01$, $n_\mathrm{trials}=20$.}
    \label{fig:sim_baseline}
\end{figure}

Figure~\ref{fig:sim_baseline} shows $g(\Delta x, \Delta y)$ for a freshly initialized, unsheared configuration. The contact microstructure is isotropic, as expected for a disordered configuration with no shear history: there is no direction or amplitude, and therefore no memory, yet written into the structure. Every plot in the main text of $g(\Delta x, \Delta y)$ should be read relative to this isotropic baseline.

\subsection{Boundary conditions}
\label{app:boundaries}

Shear is applied by affine displacements in a cell with fixed periodic images, which creates a slip plane at the top and bottom edges.
The discontinuity directly affects pair interactions within one contact distance of an edge, a band of total width $4a$ that occupies $4a/L \approx 4\%$ of the cell area.
To test its effect, we reran representative simulations with Lees--Edwards boundary conditions~\cite{LeesEdwards1972}, which keep the shear field continuous across periodic images.
The pair distribution functions $g(\Delta x, \Delta y)$ were indistinguishable.
The critical amplitude is a bit sensitive: at $N_p \approx 1000$ it is lower with Lees--Edwards boundaries by about $3-4\%$, and the difference vanishes at larger $N_p$.

\subsection{Strain increment}
\label{app:stepsize}

\begin{figure}[]
  \centering
    \includegraphics[width=0.5\textwidth]{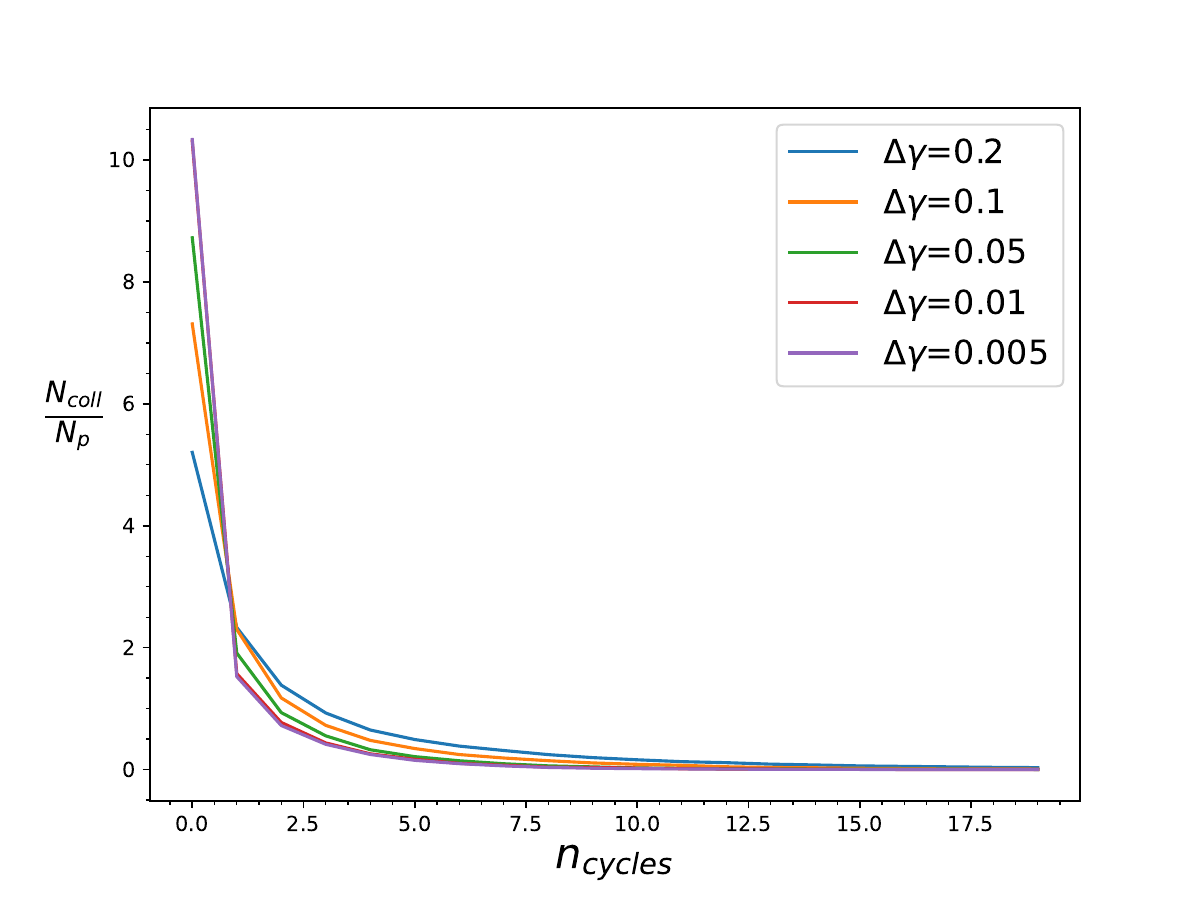}
  \caption{\protect\small\justifying Collision activity $N_\mathrm{coll}$ in each training cycle for strain increments $\Delta\gamma = 0.005$ to $0.2$, at $\gamma_T = 0.6$, $\phi = 0.35$, $N_p = 1040$, $\kappa = \sigma = 0.1a$, and $n_\mathrm{trials} = 20$.}
  \label{fig:stepsize}
\end{figure}

To choose the strain increment $\Delta\gamma$, we trained systems at $\gamma_T = 0.6$ with $\Delta\gamma$ from $0.005$ to $0.2$, that is, with $\beta = \kappa/(a\,\Delta\gamma)$ from 20 to 0.5, and recorded the collision activity in each cycle (Fig.~\ref{fig:stepsize}).
The activity in the first cycles depends on $\Delta\gamma$ and converges for $\Delta\gamma \lesssim 0.01$.
We use $\Delta\gamma = 0.05$ ($\beta = 2$); halving it does not change $\gamma_c$, $\delta$, or the late-time activity.

\subsection{System size}
\label{app:particlenumber}

\begin{figure}[]
  \centering
    \includegraphics[width=0.5\textwidth]{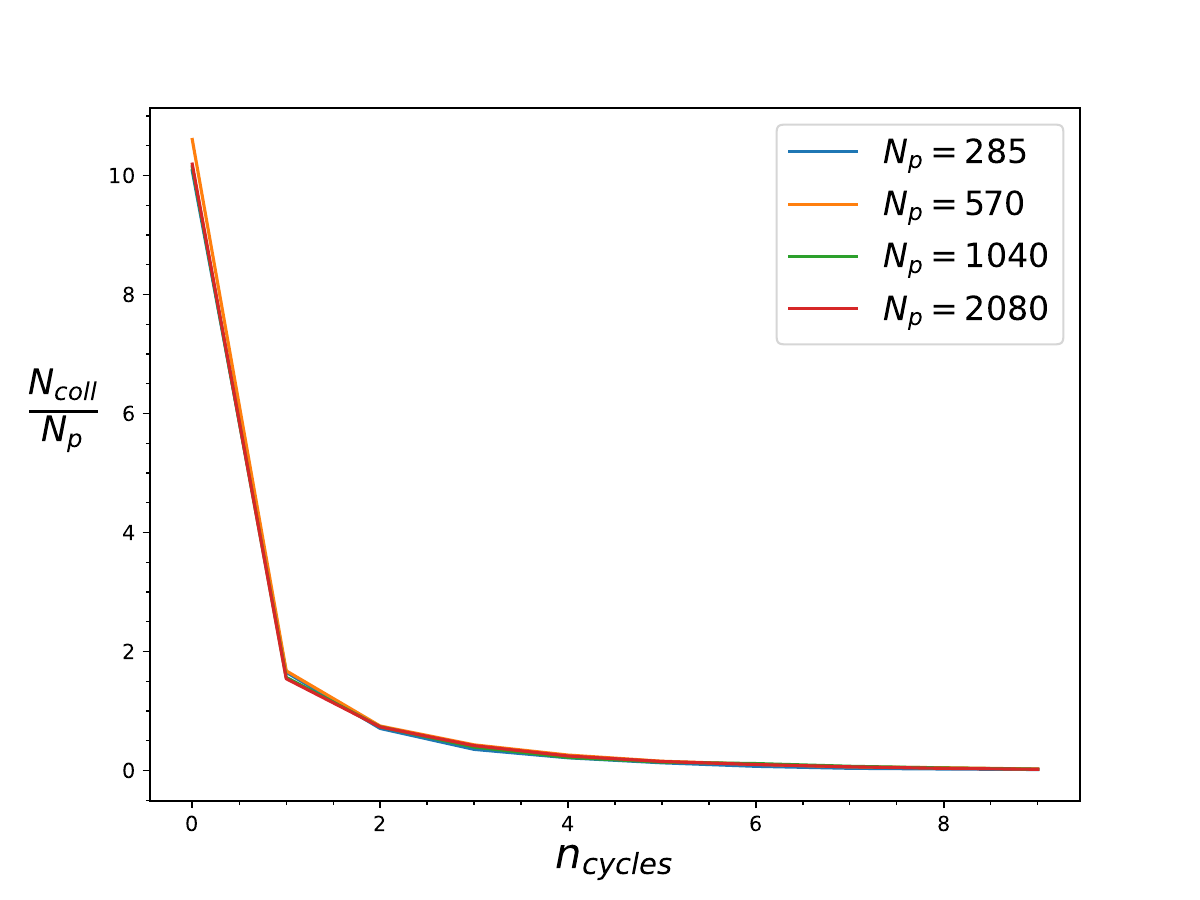}
  \caption{\protect\small\justifying Collision activity per particle, $N_\mathrm{coll}/N_p$, in each training cycle for $N_p = 285$, $570$, $1040$, and $2080$, at $\gamma_T = 0.6$, $\phi = 0.35$, $\Delta\gamma = 0.01$, $\kappa = \sigma = 0.1a$, and $n_\mathrm{trials} = 20$.}
  \label{fig:particlenumber}
\end{figure}

To check the system size, we compared the collision activity per particle, $N_\mathrm{coll}/N_p$, for $N_p = 285$ to $2080$ at $\gamma_T = 0.6$ (Fig.~\ref{fig:particlenumber}). The curves collapse, so per-particle collision statistics at this amplitude do not depend on $N$ over this range. We use $N_p = 1040$ for the pair distribution functions and $N_p = 1024$ for the parameter sweeps.

\subsection{Large amplitude: the role of noise}
\label{app:noise}

\begin{figure}[]
    \centering
    \begin{subfigure}[b]{0.235\textwidth}
        \centering
        \includegraphics[width=\linewidth]{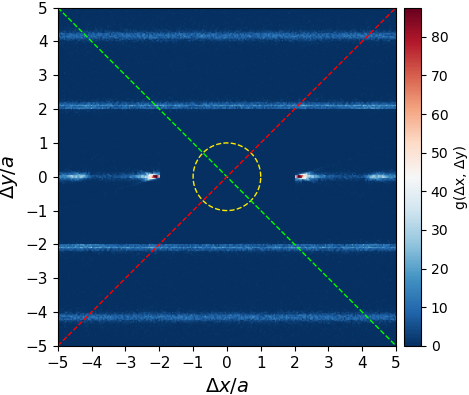}
        \caption{}
    \end{subfigure}
    \begin{subfigure}[b]{0.235\textwidth}
        \centering
        \includegraphics[width=\linewidth]{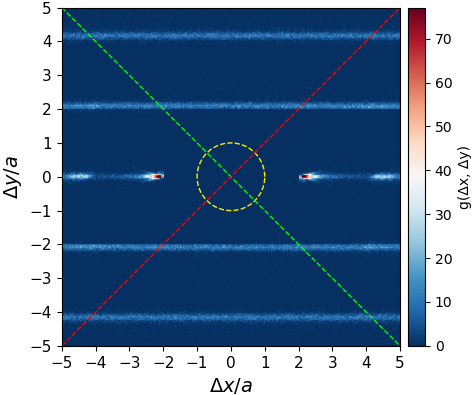}
        \caption{}
    \end{subfigure}
    \begin{subfigure}[b]{0.235\textwidth}
        \centering
        \includegraphics[width=\linewidth]{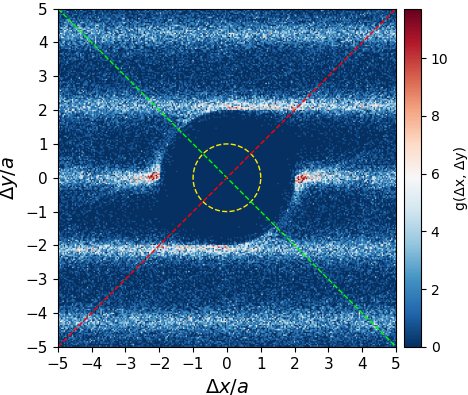}
        \caption{}
    \end{subfigure}
    \begin{subfigure}[b]{0.235\textwidth}
        \centering
        \includegraphics[width=\linewidth]{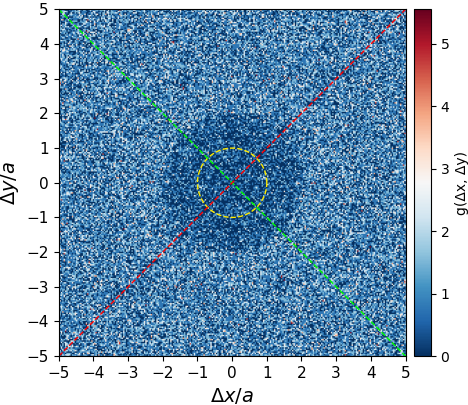}
        \caption{}
    \end{subfigure}
    \caption{\protect\small\justifying Pair correlation function $g(\Delta x, \Delta y)$ after training at strain amplitude $\gamma_T = 3$ for increasing Gaussian noise strength $\sigma$: (a) $\sigma = 10^{-4}$, (b) $\sigma = 10^{-3}$, (c) $\sigma = 10^{-2}$, and (d) $\sigma = 10^{-1}$. Separations are scaled by the particle radius $a$. At low noise (a, b), the system orders into layers along the flow direction, with sharp contact peaks at $\Delta x \approx \pm 2a$ and bands at $\Delta y \approx \pm 2a$ and $\pm 4a$. At intermediate noise (c), the layering is disrupted and an anisotropic near-contact structure is recovered, with the depleted region and contact peaks skewed relative to the flow direction. At high noise (d), the structure is nearly isotropic. Note the different color scales across panels.}
    \label{fig:gxy_noise}
\end{figure}

As shown in Sec.~\ref{sec:sim-combined-sweep}, the anisotropy of the microstructure depends on the training amplitude. For $\gamma_T < \gamma_c$, removing the noise leaves $g(\Delta x, \Delta y)$ nearly unchanged, but at large $\gamma_T$ the contact kicks alone do not produce the anisotropy. To identify what does, we fix $\gamma_T = 3$ and vary the noise strength $\sigma$ over three orders of magnitude. Figure~\ref{fig:gxy_noise} shows the resulting pair correlation functions $g(\Delta x, \Delta y)$.

For weak noise, $\sigma = 10^{-4}$ and $10^{-3}$ (Fig.~\ref{fig:gxy_noise}a,b), the repeated contact kicks at large strain amplitude drive the suspension into a layered state. Particles stack into lanes aligned with the flow direction, visible as bands at $\Delta y \approx \pm 2a$ and $\pm 4a$, with neighbors at contact along $\Delta x \approx \pm 2a$. This structure is well ordered but nearly symmetric about the flow axis, so it carries no preferred orientation along the extensional or compressional directions. 

At $\sigma = 10^{-2}$ (Fig.~\ref{fig:gxy_noise}c), the noise is large enough to break up the layers but small enough that the contact kicks still shape the near-contact region. The anisotropic microstructure is recovered: the depleted region around the reference particle is no longer symmetric, and the contact peaks are skewed away from the flow axis. But still majority of the particles are in aligned lanes.

For strong noise, $\sigma = 10^{-1}$ (Fig.~\ref{fig:gxy_noise}d), the noise overwhelms the contact kicks and $g(\Delta x, \Delta y)$ becomes nearly isotropic, retaining only a weak excluded region.

Noise therefore plays a constructive role at large strain amplitude. It suppresses the ordered layered state that the pure repulsive kicks would otherwise produce, while preserving the anisotropic near-contact structure. This anisotropy survives only in a window where the noise is comparable to the kick-induced displacements. As shown in the main text, it is this recovered anisotropic microstructure that governs the response to shear reversal at "large" strains.

\section{Pair distribution function}
\setcounter{figure}{0}
\label{app:gxy}

We estimate the pair distribution function of Eq.~(\ref{eq:gxy}) by histogramming the pair separations in each realization.
Let $H_h(\Delta x, \Delta y)$ be the number of ordered particle pairs in a square bin of side $b$, centered at $(\Delta x, \Delta y)$, for realization $h$.
The estimate is
\begin{equation}
  g(\Delta x, \Delta y) \approx \frac{1}{n_\mathrm{trials}\,N_p\rho\,b^2} \sum_{h=1}^{n_\mathrm{trials}} H_h(\Delta x, \Delta y),
  \label{eq:g_hist}
\end{equation}
where $N_p\rho\,b^2$ is the large-system normalization for uncorrelated positions.
The number of realizations $n_\mathrm{trials}$ is given in each figure caption.

\begin{figure}[t]
    \centering
    \includegraphics[width=\columnwidth]{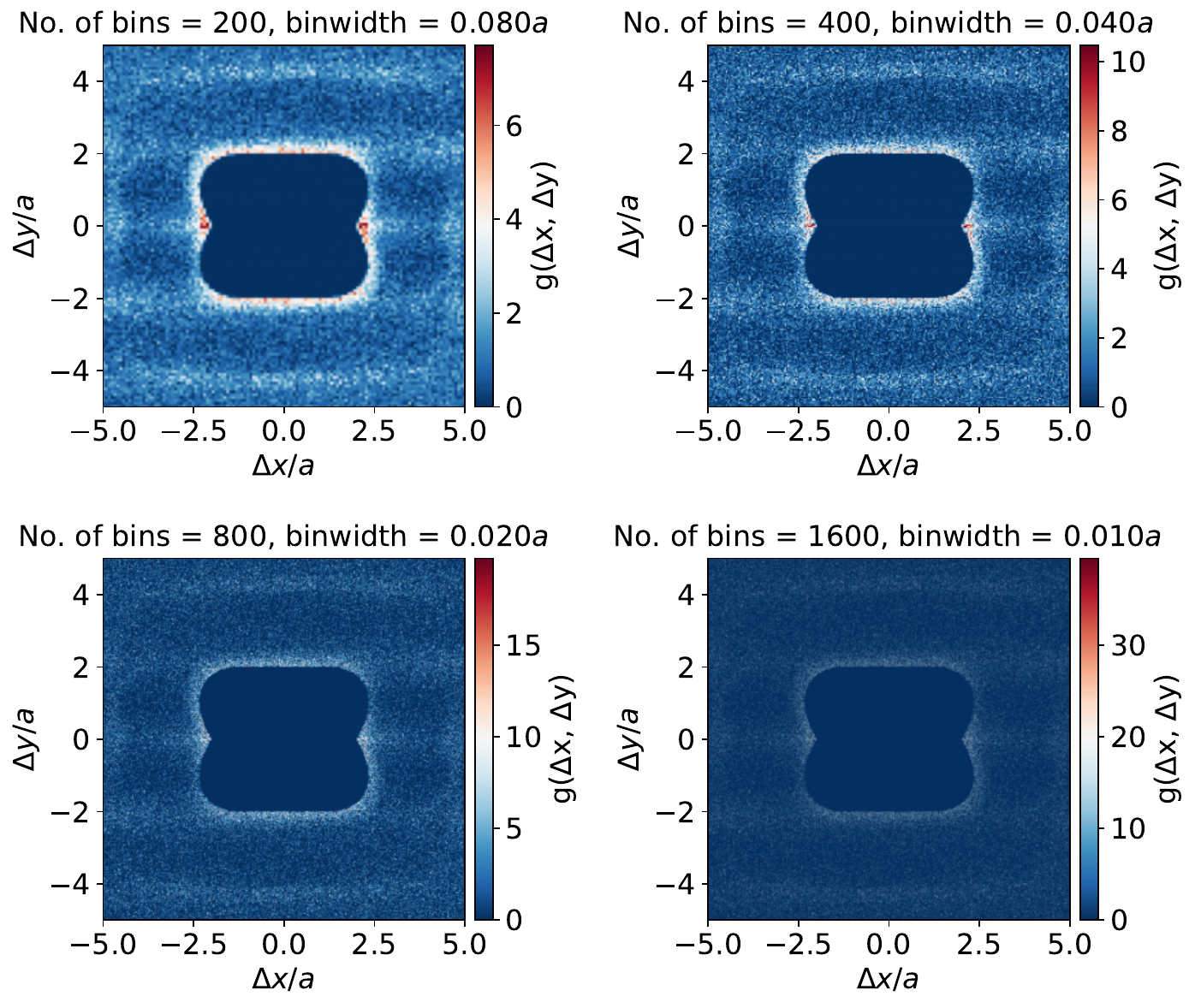}
    \caption{\protect\small\justifying Pair distribution function $g(\Delta x, \Delta y)$ for bin widths $b = 0.08a$, $0.04a$, $0.02a$, and $0.01a$ (200, 400, 800, and 1600 bins per axis).
    Parameters: $\gamma_T = 0.6$, $n_\mathrm{cyc} = 100$, $\phi = 0.35$, $N_p = 1040$, $\kappa = \sigma = 0.1a$, and $n_\mathrm{trials} = 20$.
    The color scales differ between panels.}
    \label{fig:bin_convergence}
\end{figure}

To select the bin width, we evaluated $g$ using the same configurations with $b = 0.08a$, $0.04a$, $0.02a$, and $0.01a$ (Fig.~\ref{fig:bin_convergence}).
The structure near contact is resolved at $b = 0.04a$ and $0.02a$, while coarser bins smooth the structure and finer bins increase statistical noise.
We therefore use $b = 0.04a$ throughout.

\section{Readout curves in simulation}
\setcounter{figure}{0}
\label{app:readout}

\begin{figure}[]
    \centering
    \subfloat{\includegraphics[width=0.22\textwidth]{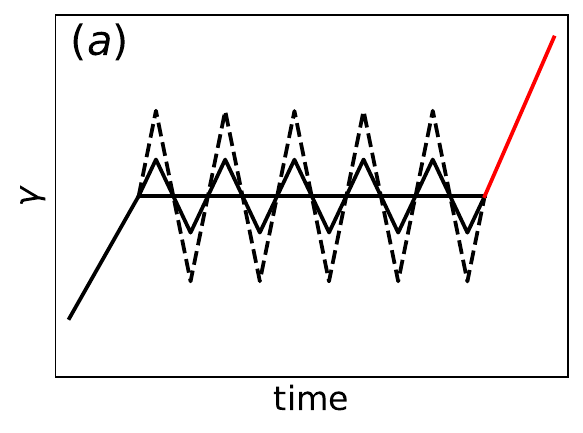}}
    \subfloat{\includegraphics[width=0.22\textwidth]{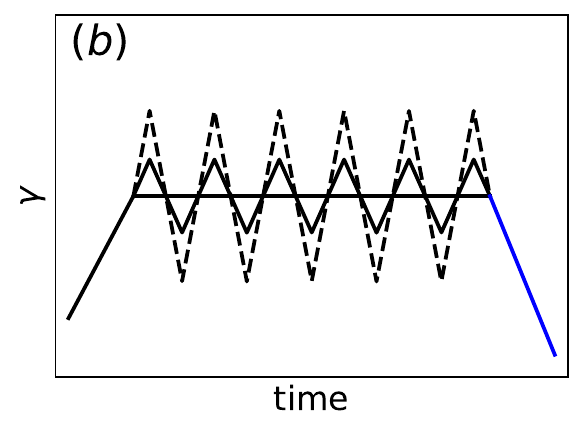}}
    \hfill
    \subfloat{\includegraphics[width=0.45\textwidth]{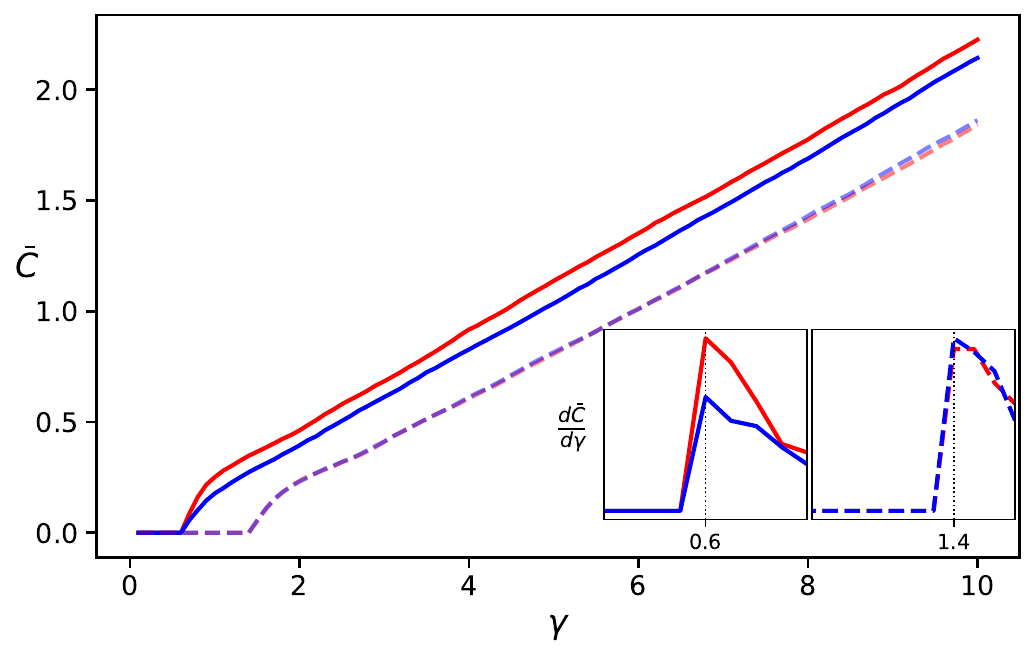}}
    \caption{\protect\small\justifying Simulated readouts after combined steady and oscillatory training.
    \textbf{(a)} Protocol with readout (red) continuing in the direction of the initial steady shear. Training is a triangular wave of amplitude $\gamma_T = 0.6$ (solid) or $\gamma_T = 1.4$ (dashed); only five cycles are drawn for clarity.
    \textbf{(b)} Protocol with readout (blue) opposite to the initial shear. A half-cycle is added so that no reversal occurs at $\gamma = 0$.
    \textbf{(c)} Cumulative new contacts per particle, $\bar{C} = C/N_p$, during readout for protocols (a) (red) and (b) (blue), at $\phi = 0.35$, $N_p = 1040$, $\sigma = 0.01$. Solid and dashed lines correspond to the two values of $\gamma_T$. No new contacts form until the readout strain exceeds $\gamma_T$. At $\gamma_T = 0.6$, the readout opposite to the initial shear forms fewer contacts, while at $\gamma_T = 1.4$ the two readouts nearly coincide. \emph{Insets}: $d\bar{C}/d\gamma$, peaking at $\gamma_T$.}
    \label{fig:modap_vis_dvis_sim}
\end{figure}

To compare directly with experiment, we reproduce the protocols of Fig.~\ref{fig:modap_vis_dvis} in simulation (Fig.~\ref{fig:modap_vis_dvis_sim}), with triangular-wave training at $\gamma_T = 0.6$ and $1.4$ and readout either along (red) or against (blue) the initial steady shear. Both memories appear in the cumulative contacts $\bar{C}(\gamma)$. Amplitude memory is sharp: because training drives the system into an absorbing state, the readout forms no new contacts until the strain exceeds $\gamma_T$, and $d\bar{C}/d\gamma$ peaks at $\gamma_T$ for both readout directions (insets), just as the derivative of the viscosity does in experiment. Directional memory is visible at $\gamma_T = 0.6$: reversing the readout forms fewer contacts, the kinematic counterpart of the lower viscosity after a shear reversal, and the peak in $d\bar{C}/d\gamma$ is strongest along the direction of preparation. At $\gamma_T = 1.4$ the two readouts nearly coincide, so the larger training amplitude has erased the directional memory while still encoding its own amplitude. As in experiment, each readout carries information about both memories, and their competition depends on $\gamma_T$.

\end{document}